\documentclass[a4paper,aps,preprint,prd,12pt,superscriptaddress,nofootinbib]{revtex4-2}

\usepackage{iftex}
\ifPDFTeX
  \pdfoutput=1
\else
  \PassOptionsToPackage{dvipdfmx}{graphicx}
  \PassOptionsToPackage{dvipdfmx}{hyperref}
  \PassOptionsToPackage{dvipdfmx}{xcolor}
\fi

\usepackage{amsmath,amssymb}
\usepackage{xcolor}
\usepackage[normalem]{ulem}
\usepackage{graphicx}
\usepackage{comment}
\usepackage{physics,cancel}
\usepackage{extarrows}
\usepackage{booktabs,tabularx}

\usepackage[colorlinks=true,
            linkcolor=blue,
            citecolor=blue,
            urlcolor=blue]{hyperref}

\usepackage{orcidlink}

\newcommand{\lrpdv}[1]{%
  \overset{\substack{\text{$\leftrightarrow$}\\ \vspace{-2.1ex}}}
  {\partial}{}_{#1}
}

\makeatletter
\let\REVTeX@makefntext\@makefntext
\long\def\@makefntext#1{%
  \def\baselinestretch{1}%
  \selectfont
  \REVTeX@makefntext{#1}%
}
\makeatother

\begin{document}
\title{
Two-component pseudo-Nambu-Goldstone and vector dark matter: Complementarity of direct detection and collider searches
}


\author{Tomohiro Abe \orcidlink{0000-0003-0849-3244}}
\email{abe.tomohiro@rs.tus.ac.jp}

\author{Takumi Ishikawa}
\email{6226701@ed.tus.ac.jp}

\affiliation{%
Department of Physics and Astronomy, 
Tokyo University of Science,
Yamazaki, Noda 278-8510, Japan
}

\begin{abstract}
We investigate a two-component dark matter (DM) scenario in a pseudo-Nambu-Goldstone (pNG) DM model based on a gauged $U(1)_X$ and a softly broken global $SU(2)_g$ symmetry. In this model, the $U(1)_X$ gauge boson $V$ can coexist with the pNG DM $\chi$ as an additional DM component. In contrast to $\chi$, whose scattering off nucleons is suppressed by the small momentum transfer, $V$ has a sizable scattering cross section with nucleons at tree level. We calculate the relic abundance of each DM component and evaluate their combined contribution to the DM-nucleon scattering cross section.
We identify regions of parameter space consistent with the observed DM relic abundance, perturbative unitarity, and current DM direct detection limits. 
We find that $V$ is produced through the pair annihilation of pNG DM particles if $\chi \bar{\chi} \to V h'$ is kinematically allowed, where $h'$ is an additional CP-even scalar particle. As a result, the vector DM accounts for $\mathcal{O}(0.1)$\% of the DM energy density for $m_\chi < m_V < 2 m_\chi - m_{h'}$. Although this small fraction sufficiently suppresses the $V$-nucleon scattering event rate to evade current constraints from DM direct detection experiments, the resulting signal can still be probed by XLZD.
We also find that $V$ behaves as a secluded DM for $m_{h'} < m_V < m_\chi$, and this region can be probed by XLZD as well.
In addition, searches for $h'$ in the $pp\to h'\to ZZ$ and $pp\to h'\to hh$ channels at the LHC and the HL-LHC are discussed.
We find that these searches are complementary to direct detection experiments and can probe the parameter region in which the direct detection signal lies within the neutrino fog.
These results demonstrate that searches for $h'$ can be an effective way to test pNG DM models, even when pNG DM itself is difficult to detect.
\end{abstract}

\maketitle
\newpage
\tableofcontents
\newpage

\section{Introduction}

The thermal dark matter (DM) scenario is widely studied in various contexts of physics beyond the Standard Model. 
In this scenario, it is assumed that DM was in the thermal bath in the early Universe, decoupled at some time, and its number density in the comoving volume is determined by the freeze-out mechanism. 
This scenario is realized if DM interacts with particles in the thermal plasma. The DM annihilation cross section is required to be $\sim 10^{-26}$~cm$^3/$s to explain the measured value of the DM energy density, $\Omega h^2 = 0.120 \pm 0.001$~\cite{1807.06209}. 
The same interaction typically predicts DM scattering off nuclei. Direct detection experiments~\cite{PandaX:2024qfu,LZ:2024zvo,XENON:2025vwd} aim to detect the scattering process. However, there is no significant signal yet.\footnote{A possible exception was recently reported by the LZ experiment~\cite{LZ:2026axp}. The event is a nucleus recoil with 248~keV recoil energy, which is larger than a typical recoil energy from ordinary elastic scattering. In this paper, we do not address this event.}
Therefore, the scattering process has to be suppressed in some way. 

The pseudo-Nambu-Goldstone (pNG) DM is a DM candidate that can be thermally produced, and the DM-nucleon scattering cross section is highly suppressed. It utilizes the low-energy behavior of the Nambu-Goldstone (NG) boson; the scattering amplitudes with the NG boson are proportional to the momentum squared and vanish in the non-relativistic limit. In Ref.~\cite{Gross:2017dan}, a global $U(1)$ symmetry is assumed in the new physics sector and is spontaneously broken. It is also explicitly but softly broken by introducing a mass term for the NG boson. The stability of the NG boson is guaranteed by an unbroken CP-like symmetry after the spontaneous breaking of the global $U(1)$ symmetry. The setup is simple and works well, but the residual $Z_2$ symmetry is spontaneously broken, leading to a domain wall problem. 
As noted in Ref.~\cite{Gross:2017dan}, the domain wall problem is avoided if the global symmetry is gauged in the UV completion. 
There are many models that realize the pNG DM by extending the global and gauge symmetries~\cite{Balkin:2018tma, Alanne:2018zjm, Karamitros:2019ewv, Jiang:2019soj, Ahmed:2020hiw, 2001.03954,2001.05910, Abe:2021byq, Okada:2021qmi, Cai:2021evx, Abe:2022mlc, Liu:2022evb, Otsuka:2022zdy, Maji:2023fba, Mohapatra:2023aei, Abe:2024vxz, Biswas:2024wbz, Abe:2024lzj, Sheikh:2025qym,Biekotter:2025vxl,Akamatsu:2025wee,Sheikh:2026tjy,Farzand:2026kkk}.

In this paper, we revisit a simple pNG DM model proposed in Ref.~\cite{Abe:2022mlc}. In the model, a complex scalar field $\chi$ behaves as pNG DM. It is absolutely stable due to a U(1) global symmetry. There is also a new gauge boson $V$, which can decay only into $\chi \bar{\chi}$. Consequently, $\chi$ is only the DM candidate for $m_V  >  2 m_\chi$. On the other hand, $V$ is also stable for $m_V < 2 m_\chi$, leading to a two-component DM scenario. In the previous work~\cite{Abe:2022mlc}, it was shown that both single-component and two-component scenarios work, but the $U(1)_X$ gauge coupling $g_D$ is typically required to be $g_D \gtrsim \mathcal{O}(1)$.
In the current work, we scan wider parameter regions and find that the model can successfully explain the relic abundance in regions of the parameter space where $g_D \lesssim 1$ in the two-component DM scenario. We also find the bouncing behavior in the evolution of the yield of $V$ for $m_V > m_\chi$, 
which was also found in another pNG DM model~\cite{DiazSaez:2023wli,Abe:2024lzj}. 
Although the number density of $V$ created by the bouncing effect is small and thus the $V$-nuclei scattering event is suppressed, it helps to test the model in future DM direct detection experiments. 
We also find that the parameter region where $V$ is the dominant DM component and behaves as secluded DM~\cite{Pospelov:2007mp}. In this region, the model can evade the current constraints from DM direct detection experiments. 
Furthermore, we discuss the current bounds and future prospects of the model in direct detection experiments and in searches for an extra scalar $h’$ at collider experiments.

The rest of the paper is organized as follows. 
In Sec.~\ref{sec:model}, we review the model proposed in Ref.~\cite{Abe:2022mlc}.
In Sec.~\ref{sec:relic}, we investigate the relic abundance for the two-component scenario in the model. 
After finding parameter points that reproduce the correct relic abundance, 
we discuss the current and future prospects for DM direct detection in this model in Sec.~\ref{Sec:direct_detection}. 
We also discuss the heavy scalar search in collider experiments in Sec.~\ref{sec:HeavyScalarSearch}. 
Section~\ref{sec:conclusion} is devoted to our conclusion.
In Appendix~\ref{app:annihilation}, we show the analytic expressions for the annihilation cross sections of pNG and vector DM.

\section{Model}\label{sec:model}

We briefly review a pseudo-Nambu--Goldstone dark matter model proposed in Ref.~\cite{Abe:2022mlc}. 
The model has a global $SU(2)_g$ symmetry and a local $U(1)_X$ symmetry in addition to the SM gauge symmetry. 
A new scalar field $\phi$ is introduced. 
It is an $SU(2)_g$ doublet, charged under $U(1)_X$, and is singlet under the SM gauge symmetry. 
To be specific, it transforms as 
\begin{align}
    \phi \to e^{iT^a\theta_g^a} e^{i\theta_X(x)/2}\phi,
\end{align}
where $T^a$ are the generators of $SU(2)_g$.  
All the SM fields are singlets under $SU(2)_g \times U(1)_X$.

The $SU(2)_g \times U(1)_X$ symmetry is spontaneously broken into a global $U(1)_D$ symmetry, under which $\phi$ transforms as
\begin{align}
    \phi \to e^{i(T^3 + \frac{1}{2}) \theta}\phi.
\end{align}
This spontaneous symmetry breaking generates two Nambu-Goldstone (NG) bosons and a would-be NG boson eaten by the $U(1)_X$ gauge field. 

The NG boson obtains mass by the explicit breaking of the $SU(2)_g$ global symmetry by the soft breaking mass term,
\begin{align}
 \phi^\dagger T^3 \phi,
\end{align}
which breaks $SU(2)_g$ down into $U(1)_g$. As a result, 
the true symmetry breaking is $U(1)_g \times U(1)_X \to U(1)_D$, and 
the NG boson becomes the pseudo-NG boson. 

The model also has a discrete symmetry $\mathcal{C}$, under which $\phi$ and the $U(1)_X$ gauge field $V_\mu$ transform as 
\begin{align}
    \phi \to \phi^*,
    \qquad
    V_\mu \to -V_\mu.
    \label{eq:dark_charge_conjugation}
\end{align}
All the SM fields are unchanged under this discrete symmetry. 
This symmetry is interpreted as charge conjugation in the dark sector,
and is not broken by the vacuum expectation value (VEV) of $\phi$. 
As a consequence of this discrete symmetry, 
the gauge kinetic mixing between the $U(1)_X$ gauge field and the SM hypercharge gauge field is forbidden. 
Also, $V$ is stabilized by this discrete symmetry depending on the mass spectrum, as we will discuss in Sec.~\ref{sec:DM-candidate}.

The scalar potential is given by 
\begin{align}
    V
    =
    \mu_H^2 H^\dagger H
    + \mu_\phi^2 \phi^\dagger\phi
    + \lambda_H (H^\dagger H)^2
    + \lambda_\phi(\phi^\dagger\phi)^2
    + \lambda_{H\phi}(H^\dagger H)(\phi^\dagger\phi)
    + \mu_\chi^2 \phi^\dagger T^3\phi,
    \label{eq:scalar_potential}
\end{align}
where $H$ is the SM Higgs field. 
The last term softly breaks the global $SU(2)_g$ symmetry into $U(1)_g$.

\subsection{Mass spectrum}
The scalar fields are parametrized as
\begin{align}
    H
    =
    \begin{pmatrix}
        i\pi_{W^+} \\
        \dfrac{v+\sigma-i\pi_Z}{\sqrt{2}}
    \end{pmatrix},
    \qquad
    \phi
    =
    \begin{pmatrix}
        i\chi \\
        \dfrac{v_s+s-i\chi_V}{\sqrt{2}}
    \end{pmatrix},
    \label{eq:field_parametrization}
\end{align}
where $v$ and $v_s$ are the VEVs of the scalar fields, $\sigma$ and $s$ are the CP-even scalar fields, and $\chi$ is the pseudo-NG boson. 
The would-be NG bosons for $W^+$, $Z$, and $V$ are denoted as 
$\pi_{W^+}$, $\pi_Z$, and $\chi_V$, respectively. 
Under the global $U(1)_D$ symmetry, only $\chi$ transforms as $\chi \to e^{i \theta} \chi$ and all the other fields are singlet under $U(1)_D$. 
As a result, $\chi$ is stable and is a DM candidate of this model. 

The scalar potential is minimized with the VEVs shown above if the  
following conditions are satisfied,
\begin{align}
 \mu_H^2
 &=
 -\lambda_H v^2
 -\frac{1}{2}\lambda_{H\phi}v_s^2,
 \\
 \mu_\phi^2
 &=
 \frac{1}{2}\mu_\chi^2
 -\frac{1}{2}\lambda_{H\phi}v^2
 -\lambda_\phi v_s^2 .
\end{align}
Using these conditions, the scalar mass terms are given by
\begin{align}
 {\cal L}
 \supset
 -\mu_\chi^2 \chi^\dagger \chi
 -\frac{1}{2}
 \begin{pmatrix}
 \sigma & s
 \end{pmatrix}
 \begin{pmatrix}
 2\lambda_H v^2 & \lambda_{H\phi}vv_s \\
 \lambda_{H\phi}vv_s & 2\lambda_\phi v_s^2
 \end{pmatrix}
 \begin{pmatrix}
 \sigma \\ s
 \end{pmatrix}.
\label{eq:scalar-mass}
\end{align}
It is found that the mass of the pseudo-NG boson $m_\chi$ is given by $\mu_\chi$. 
The mass eigenstates of the CP-even scalars, denoted by $h$ and $h'$, are 
obtained by diagonalizing the second term in Eq.~\eqref{eq:scalar-mass}, and are related by $\sigma$ and $s$ by the mixing angle $\theta_h$ as
\begin{align}
 \begin{pmatrix}
 \sigma \\ s
 \end{pmatrix}
 =
 \begin{pmatrix}
 c_\theta & s_\theta \\
 -s_\theta & c_\theta
 \end{pmatrix}
 \begin{pmatrix}
 h \\ h'
 \end{pmatrix},
\end{align}
where $c_\theta=\cos\theta_h$ and $s_\theta=\sin\theta_h$. 
We identify $h$ as the SM-like Higgs boson and $h'$ as the new Higgs boson.
The masses of $h$ and $h'$ are denoted by $m_h \simeq 125$~GeV and $m_h'$, respectively.

The mass of the gauge field $V$, $m_V$, is given by 
\begin{align}
 m_V = \frac{g_D v_s}{2}, 
\end{align}
where $g_D$ is the $U(1)_X$ gauge coupling.

\subsection{Relevant interactions}
Triple and quartic scalar interactions are determined by the scalar quartic couplings.
They are expressed by the mixing angle, the VEVs, and the masses of $h$ and $h'$. We find that 
\begin{align}
 \lambda_H
 &=
 \frac{m_h^2 c_\theta^2 + m_{h'}^2 s_\theta^2}{2v^2},
 \\
 \lambda_\phi
 &=
 \frac{m_h^2 s_\theta^2 + m_{h'}^2 c_\theta^2}{2v_s^2},
 \\
 \lambda_{H\phi}
 &=
 \frac{(m_{h'}^2-m_h^2)s_\theta c_\theta}{vv_s}.
\end{align}

The interactions relevant to the direct detection and collider processes are
\begin{align}
 {\cal L}
 \supset&
 -g_{\chi\chi h}\chi^\dagger\chi h
 -g_{\chi\chi h'}\chi^\dagger\chi h'
 -g_{\bar f f h}\bar f f h
 -g_{\bar f f h'}\bar f f h',
\end{align}
where
\begin{align}
 g_{\chi\chi h} =  -\frac{m_h^2}{v_s}s_\theta,
&&
 g_{\chi\chi h'} = \frac{m_{h'}^2}{v_s}c_\theta,
&&
 g_{\bar f f h} = \frac{m_f}{v}c_\theta,
&&
 g_{\bar f f h'} = \frac{m_f}{v}s_\theta.
\end{align}
Here, $f$ denotes the SM fermions, and $m_f$ is the SM fermion mass.

The vector-scalar interaction terms relevant to the following discussion are given by 
\begin{align}
 {\cal L}
 \supset
 -i g_{V\chi\chi}V^\mu
 \left(
 \chi^\dagger \lrpdv{\mu} \chi
 \right)
 +\frac{1}{2}g_{VVh}V^\mu V_\mu h
 +\frac{1}{2}g_{VVh'}V^\mu V_\mu h',
\label{eq:Vchichi-and-Vhh-int}
\end{align}
where
$\chi^\dagger \lrpdv{\mu} \chi = \chi^\dagger \partial_\mu \chi - (\partial_\mu \chi^\dagger)\chi$, 
and 
\begin{align}
 g_{V\chi\chi}
 =
 \frac{m_V}{v_s},
\qquad
 g_{VVh}
 =
 -\frac{2m_V^2}{v_s}s_\theta,
\qquad
 g_{VVh'}
 =
 \frac{2m_V^2}{v_s}c_\theta.
\end{align}
The trilinear Higgs interactions are defined by
\begin{align}
 {\cal L}
 \supset
 -\frac{1}{3!}g_{hhh}h^3
 -\frac{1}{2!}g_{hhh'}h^2h'
 -\frac{1}{2!}g_{hh'h'}hh'^2
 -\frac{1}{3!}g_{h'h'h'}h'^3,
\end{align}
where
\begin{align}
 g_{hhh}
 &=
 3m_h^2
 \left(
 \frac{c_\theta^3}{v}
 -
 \frac{s_\theta^3}{v_s}
 \right),
 \\
 g_{hhh'}
 &=
 c_\theta s_\theta
 \left(
 2m_h^2+m_{h'}^2
 \right)
 \left(
 \frac{c_\theta}{v}
 +
 \frac{s_\theta}{v_s}
 \right),
 \\
 g_{hh'h'}
 &=
 -c_\theta s_\theta
 \left(
 m_h^2+2m_{h'}^2
 \right)
 \left(
 \frac{c_\theta}{v_s}
 -
 \frac{s_\theta}{v}
 \right),
 \\
 g_{h'h'h'}
 &=
 3m_{h'}^2
 \left(
 \frac{c_\theta^3}{v_s}
 +
 \frac{s_\theta^3}{v}
 \right).
\end{align}

\subsection{Dark matter candidates}\label{sec:DM-candidate}
There are two global symmetries, $U(1)_D$ and $\mathcal{C}$, in the dark sector. 
They can stabilize new particles. 
Under the $U(1)_D$ global symmetry, only $\chi$ transforms, and thus $\chi$ is absolutely stable.
On the other hand, $\chi$ and $V$ transform under the discrete symmetry $\mathcal{C}$ as\footnote{The would-be NG boson $\chi_V$ also transforms as the same as $V$, but it is unphysical field.}
$\chi \to -\bar{\chi}$ and $V_\mu \to -V_\mu$. 
As a consequence, only the possible decay mode of $V$ is $V \to \chi \bar{\chi}$.  
This decay mode is kinematically forbidden for $ m_V < 2 m_\chi$. 
Because $\chi$ is absolutely stable, $V$ becomes stable for $ m_V < 2 m_\chi$.
In this case, the model realizes a two-component DM scenario.

To summarize, the model contains both single component and two-component DM scenarios. 
For $m_V > 2 m_\chi$, only $\chi$ is stable and the DM candidate. 
For $m_V < 2 m_\chi$, both $\chi$ and $V$ are stable and two-component DM scenario is realized.

\subsection{Parameters}

There are seven model parameters,
\begin{align}
\left(
\mu_H^2,\ \mu_\phi^2,\ \lambda_H,\ \lambda_\phi,\ 
\lambda_{H\phi},\ \mu_\chi^2,\ g_D
\right).
\end{align}
Instead of them, we take the following seven
physical parameters as inputs:
\begin{align}
\left(
v,\ v_s,\ m_h,\ m_{h'},\ \theta_h,\ m_\chi,\ m_V
\right).
\end{align}
Among them, $v$ and $m_h$ are fixed by the SM Higgs measurements as
$v\simeq 246~{\rm GeV}$ and $m_h\simeq 125~{\rm GeV}$~\cite{ParticleDataGroup:2024cfk}.
Thus, the remaining free parameters are
\begin{align}
\left(
v_s,\ m_{h'},\ \theta_h,\ m_\chi,\ m_V
\right).
\end{align}

\subsection{The DM-nucleon scattering}\label{subsec:DM-N-scatt}

The vector DM component $V$ scatters off nucleons $N$ at tree level through $h$ and $h'$ exchange. Its spin-independent (SI) scattering cross section, $\sigma_{\mathrm{SI}}^V$, is given by
\begin{align}
    \sigma_{\mathrm{SI}}^V
    &= \frac{1}{4\pi}\left(\frac{m_N\mu_{VN}}{m_V}\right)^2\left[2s_\theta c_\theta\frac{m_V^2}{vv_s}\left(\frac{1}{m_h^2}-\frac{1}{m_{h'}^2}\right)\right]^2f_N^2
    \nonumber\\
    &
    \simeq 8.46\times10^{-46}~\mathrm{cm^2}\left(\frac{m_V}{1~\mathrm{TeV}}\right)^2\left(\frac{v}{v_s}\right)^2\left(\frac{c_\theta s_\theta}{0.01}\right)^2\left(1-\frac{m_h^2}{m_{h'}^2}\right)^2, 
\end{align} 
where $m_N$ is the nucleon mass, 
$\mu_{VN}=m_Vm_N/(m_V+m_N)$ is the reduced mass of the $V$--$N$ system, 
and 
$f_N\simeq0.28$.
Here, we assume $m_V\gg m_N$, so that $\mu_{VN}\simeq m_N=0.939$~GeV.

\begin{figure}[tbp]
    \centering
    \includegraphics[width=0.3\linewidth]{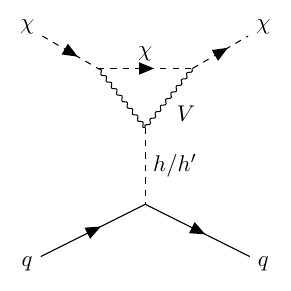}
    \caption{
    Feynman diagram for the dominant contribution of $\chi$--$N$ scattering amplitude.
    }
    \label{Fig:chi_N_diagram}
\end{figure}

In contrast to the $V$--$N$ scattering, 
the $\chi$--$N$ scattering cross section, $\sigma_{\text{SI}}^\chi$, is highly suppressed by the small momentum transfer and negligible at the tree level~\cite{Gross:2017dan}.
This suppression originates from the low-energy behavior of NG bosons. 
However, $\chi$ and $\bar{\chi}$ are pNG bosons, as their mass term softly breaks the global $SU(2)_g$ symmetry. Consequently, loop contributions to $\chi$--$N$ scattering arise without the momentum transfer suppression~\cite{Ishiwata:2018sdi,Azevedo:2018exj,Glaus:2020ihj}. 
We use the result obtained in the previous study of this model~\cite{Abe:2022mlc}. The dominant loop contribution arises from the diagram involving $V$ shown in Fig.~\ref{Fig:chi_N_diagram}.
 Its contribution to the SI cross section is proportional to $s_\theta^2 g_D^8$ and is enhanced at large $m_V$ and $v/v_s$.

These SI cross sections cannot be directly compared with the experimental limits, which are derived under the assumption of single-component DM.
We discuss how to compare our two-component DM scenario with the experimental limits in Sec.~\ref{Sec:direct_detection}.

\subsection{Existing constraints}\label{sec:constraints}
In this section, we overview the constraints discussed in Ref.~\cite{Abe:2022mlc}

\subsubsection{Perturbative unitarity}
Two-to-two scattering processes for the scalar bosons give the following perturbative unitarity (PU) bound on the scalar quartic couplings,
\begin{align}
    |\lambda_H| &< 4 \pi, \\
    |\lambda_\phi| &< 4 \pi, \\
    |\lambda_{H \phi}| &< 8 \pi, \\
    |3 \lambda_H + 3\lambda_\phi \pm \sqrt{9(\lambda_\phi - \lambda_H)^2 + 4 \lambda_{H \phi}^2}| &< 8 \pi.
\end{align}
The PU bound on the gauge coupling $g_D$ is obtained from $V\chi \to V\chi$ as,
\begin{align}
    g_D < \sqrt{16 \pi}.
\end{align}
We also use $\alpha_D$, which is defined by
\begin{align}
    \alpha_D = \frac{g_D^2}{4\pi}.\label{eq:def-of-alphaD}
\end{align}
In terms of $\alpha_D$, the PU bound is given by $\alpha_D < 4$.

\subsubsection{Higgs couplings}\label{sec:Higgs_couplings}
The mixing between the SM Higgs boson and the new Higgs boson modifies the
couplings of the observed Higgs boson to the SM particles. In the model,
the corresponding coupling modifiers are given by
\begin{align}
    \kappa_V = \frac{g_{hVV}}{g^{\mathrm{SM}}_{hVV}} = c_\theta,
    \qquad
    \kappa_F = \frac{g_{hff}}{g^{\mathrm{SM}}_{hff}} = c_\theta ,
\end{align}
where 
$g_{hVV}$ is the $h$ coupling to the SM electroweak gauge bosons $(V=W,Z$),  
$g_{hff}$ is the $h$ coupling to the SM fermions,
$g^{\mathrm{SM}}_{hVV}$ and $g^{\mathrm{SM}}_{hff}$ are the corresponding SM Higgs couplings.
Precision measurements of the Higgs couplings constrain the mixing angle $\theta_h$.
From the current Higgs coupling measurements, we obtain the following bounds at $95\%$ CL,
\begin{align}
    \label{Eq:sh_bound}
    s_\theta <
    \begin{cases}
         0.31 \ &\text{(ATLAS~\cite{ATLAS-CONF-2025-006})},
        \\
         0.23 \ &\text{(CMS~\cite{CMS:2022dwd})}.
    \end{cases}
\end{align}

The projected sensitivities to $\kappa_Z$ are $\pm 0.011$ at the HL-LHC and $\pm 0.005$ at the HE-LHC at $68\%$ probability.
Using the relation $\kappa_Z=c_\theta=\sqrt{1-s_\theta^2}$, we obtain the following projected bounds
\begin{align}
    \label{Eq:sh_prospect}
    s_\theta <
    \begin{cases}
        0.148 & \text{(HL-LHC~\cite{Cepeda:2019klc})},\\
        0.100 & \text{(HE-LHC~\cite{Cepeda:2019klc})}.
    \end{cases}
\end{align}

\subsubsection{Higgs invisible decay}
If $m_\chi < m_h/2$, the SM-like Higgs boson can decay into $\chi \bar{\chi}$. 
Similarly, the $h \to VV$ channel opens for $m_{V} < m_h/2$. The $V$ is either stable or decay only into $\chi \bar{\chi}$, and thus both $h \to \chi \bar{\chi}$ and $h \to VV$ are invisible decay channels. 
The Higgs invisible decay branching ratio is given by
\begin{align}
    \mathrm{BR_{inv}}
    =
    \frac{\Gamma(h \to \chi \bar{\chi})+\Gamma(h \to VV)}{\Gamma_h},
\end{align}
where $\Gamma_h$ is total decay width of SM-like Higgs and
\begin{align}
    \Gamma(h \to \chi \bar{\chi})
    &=
    \frac{1}{16 \pi} \frac{g_{\chi \chi h}^2}{m_h}
    \sqrt{1-\frac{4m_\chi^2}{m_h^2}},
    \\
    \Gamma(h \to VV)
    &=
    \frac{1}{32 \pi} \frac{g_{VV h}^2}{m_h}
    \left(2+\frac{(m_{h}^2-2m_V^2)^2}{4m_V^4}\right)
    \sqrt{1-\frac{4m_V^2}{m_h^2}}.
\end{align}
The Higgs invisible decay channel is searched by the  ATLAS and CMS experiments, and the upper bounds are obtained at 95\% CL as
\begin{align}
    \mathrm{BR_{inv}} <
    \begin{cases}
        0.107 \ \text{(ATLAS~\cite{ATLAS:2023tkt})}, \\
        0.15 \ \text{(CMS~\cite{CMS:2023sdw})}.
    \end{cases}
\end{align}
These limits exclude most of the $m_\chi < m_h/2$ and $m_V < m_h/2$ region.

\section{Relic abundance}\label{sec:relic}

As discussed in Sec.~\ref{sec:model}, 
the model contains both the single-component scenario 
and the two-component scenario. 
In this work, we focus on the two-component scenario.  
In this section, we calculate the relic abundance of $\chi$ and $V$. 
Since both DM candidates interact with all the SM particles by exchanging $h$ or $h'$, 
they are thermally produced. 

The total DM energy density is given by
$m_\chi (n_\chi + n_{\bar{\chi}}) + m_V n_V $,
where $n_{X}$ is the number density of $X$.
The time evolution of the number densities are determined by Boltzmann equations. 
The relevant processes for the collision terms are two-to-two processes.  

\subsection{Number changing processes for the pNG DM}\label{sec:pNG-ann}

First, we discuss number changing processes for the pNG DM. 
They proceeds with pair annihilation processes of $\chi$ and $\bar{\chi}$ because only the pNG DM is charged under the remaining $U(1)_D$ global symmetry.
There are several pair annihilation channels.

\begin{figure}[tbp]
    \centering
    \includegraphics[width=0.55\linewidth]{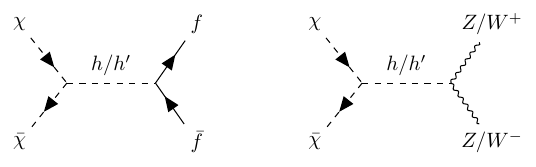}
    \caption{
    Feynman diagrams for  $\chi \bar{\chi} \to f \bar{f},ZZ,W^+ W^-$. 
    }
    \label{Fig:chi_SM_Diagram}
\end{figure}

Annihilation into SM fermions ($\chi \bar{\chi} \to f \bar{f}$) 
and weak gauge bosons ($\chi \bar{\chi} \to W^+ W^-, ZZ$) proceeds by exchanging $h$ and $h'$ in the $s$-channel, as shown in Fig.~\ref{Fig:chi_SM_Diagram}.
Their cross sections are proportional to $s_\theta^2 c_\theta^2$.
As discussed in Sec.~\ref{sec:constraints}, the mixing angle $\theta_h$ should be small and thus the cross sections of these processes are suppressed by $s_\theta^2$. 

\begin{figure}[tbp]
    \centering
    \includegraphics[width=0.7\linewidth]{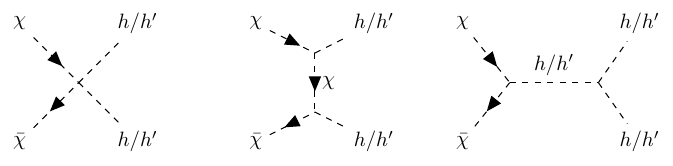}
    \caption{
    Feynman diagrams for $\chi \bar{\chi} \to hh, hh', h'h'$. 
    The $u$-channel diagrams are implicit.
    }
    \label{Fig:chi_Higgs_Diagram}
\end{figure}
The annihilation processes into $hh$, $hh'$, $h'h'$ originate from contact interactions, $t$- and $u$-channels exchanging $\chi$, as well as the $s$-channel exchange of $h$ and $h'$.  
The diagrams are shown in Fig.~\ref{Fig:chi_Higgs_Diagram}.
The processes with $h$ are suppressed by $s_\theta^2$, while $h'h'$ is proportional to $c_\theta^2$ and not suppressed by small $\theta_h$. 
Thus, $\chi \bar{\chi} \to h'h'$ is one of the main annihilation channels of $\chi \bar{\chi}$ if it is kinematically allowed.

\begin{figure}[tbp]
\centering
\includegraphics[width=0.7\linewidth]{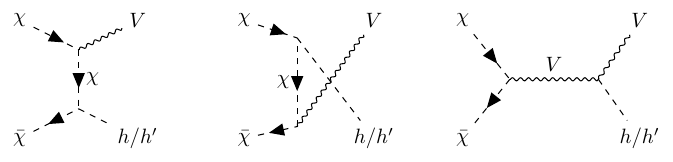}
\caption{
    Feynman diagrams for semi-annihilation processes.
    Reading the diagrams from left to right, they correspond to $\chi \bar{\chi} \to V h$ and $\chi \bar{\chi}\to V h'$. Reading them from top to bottom, they correspond to $\chi V \to \chi h$ and $\chi V \to \chi h'$.
}
\label{Fig:SemiAnniDiagram}
\end{figure}

A pair of $\chi$ and $\bar{\chi}$ can also annihilate into $Vh$ and $Vh'$ by the processes shown in Fig.~\ref{Fig:SemiAnniDiagram}. These semi-annihilation processes produce the vector DM and play an essential role determining the relic abundance of $V$ for $m_\chi < m_V $ as we will see below. Similar to the processes with two-scalar final states, $\chi \bar{\chi} \to Vh$ is suppressed by $s_\theta^2$, while $\chi \bar{\chi} \to Vh'$ is not. 

\begin{figure}[tbp]
    \centering
    \includegraphics[width=0.7\linewidth]{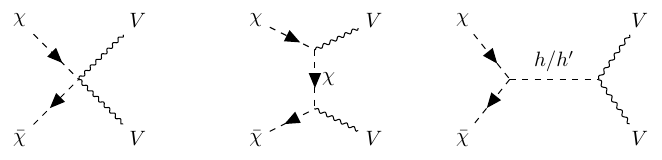}
    \caption{
    Feynman diagrams for the conversion process.
    Reading the diagrams from left to right, they correspond to $\chi \bar{\chi} \to V V$, while reading them from right to left, they correspond to $VV \to \chi \bar{\chi}$, respectively.
    Note that the $u$-channel diagrams are implicit for either process.
    }
    \label{Fig:ConversionDiagram}
\end{figure}

Furthermore, there is a conversion process, $\chi \bar{\chi} \to VV$, which is shown in Fig.~\ref{Fig:ConversionDiagram}.
The cross section of this process is not suppressed by small $\theta_h$. 

\begin{table}[tbp]
\centering
{\tabcolsep = 1truemm
\begin{tabular}{clcc}
\toprule
$s_\theta$ dependence 
&
$\chi \bar{\chi}$  
&
$VV$   
&
$V \chi$ 
\\ \midrule
$\mathcal{O}(s_\theta^0)$  
& 
\begin{tabular}{@{}l@{}} 
$h'h'$\\ $VV$ \\ $Vh'$
\end{tabular}
& 
\begin{tabular}{@{}l@{}} 
$h'h'$\\ $\chi \bar{\chi}$
\end{tabular}
& 
$h' \chi$ 
\\
\midrule
$\mathcal{O}(s_\theta^2)$  
& 
\begin{tabular}{@{}l@{}} 
$f \bar{f}$\\
$W^+ W^- $\\
$ZZ $\\
$hh$\\
$hh'$\\
$Vh$\\
\end{tabular}
&  
\hspace{4 mm}
\begin{tabular}{@{}l@{}}
$f \bar{f}$\\
$W^+ W^- $\\
$ZZ $\\
$hh$\\
$hh'$\\
\end{tabular} 
& 
$h \chi$ 
\\
\bottomrule
\end{tabular}
}
\caption{
The relevant annihilation channels for the DM candidates and their $s_\theta$ dependence of cross section. 
The first row shows the initial states, and the second and third rows show possible final states for the initial state in the same column. 
Here, $f$ denotes the SM fermions, and we assume a small $\theta_h$.
The $V\bar{\chi}$ annihilation channel is not shown separately, since it is related to $V\chi$ by charge conjugation.
}
\label{tab:ann-processes}
\end{table}
We summarize the $\theta_h$ dependence of each process in the second column in Table~\ref{tab:ann-processes}. 
The annihilation channels into $h'h', VV$, and $Vh'$ are not suppressed by small $\theta_h$ and dominate over other channels containing the SM particles once these channels kinematically open, namely for $m_\chi > m_{h'}$ or $m_\chi > m_{V}$. Note that $h'$ decays into the SM particle, thus  the model is classified into the secluded DM scenario if $\chi \bar{\chi} \to h'h'$ is the dominant annihilation channel. 
Although the $\mathcal{O}(s_\theta^2)$ processes are typically negligible,  there is an exceptional case. If the processes proceed via $s$-channel and the mass of the mediator particle is about twice the DM mass, the cross section is resonantly enhanced~\cite{Griest:1990kh}. In such a case, the cross section is significant even if it is proportional to $s_\theta^2$.

\begin{figure}[tbp]
    \centering
    \includegraphics[width=0.45\linewidth]{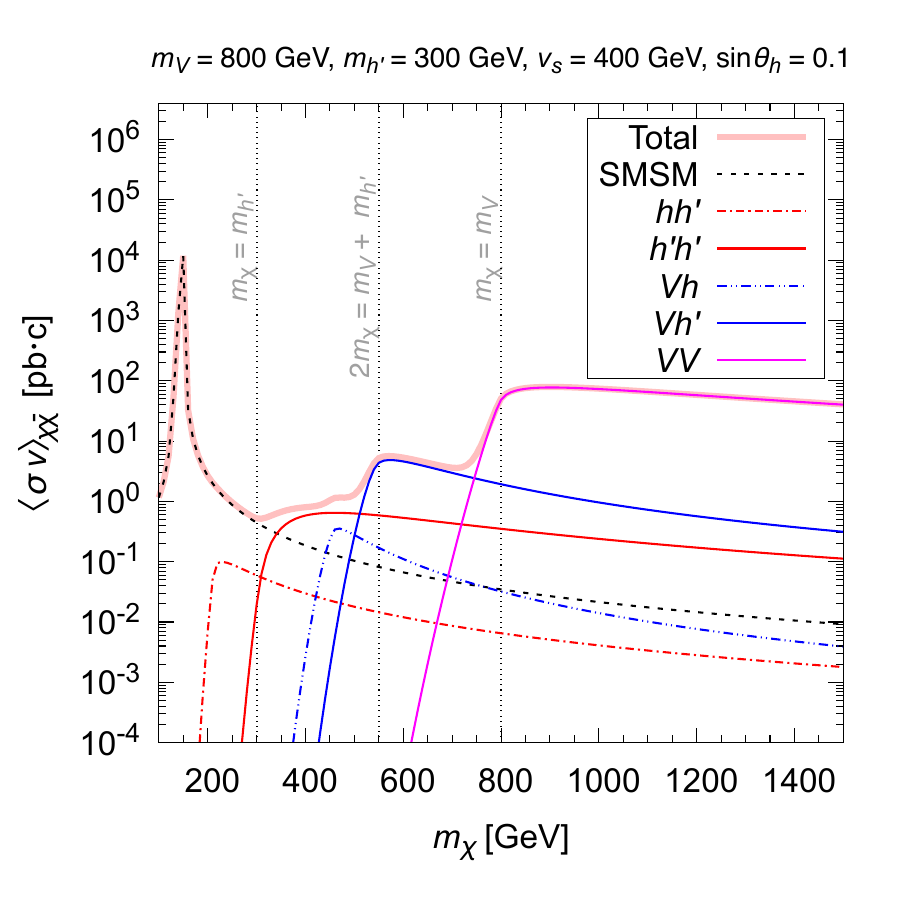}
    \includegraphics[width=0.45\linewidth]{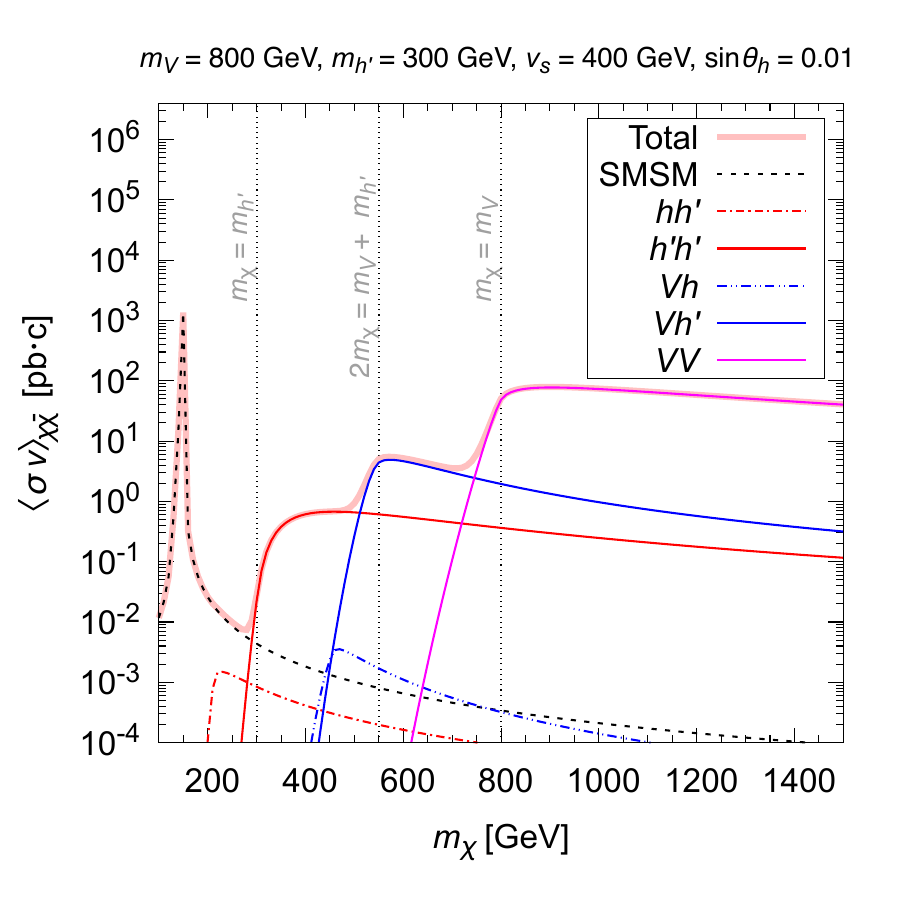}\\
    \includegraphics[width=0.45\linewidth]{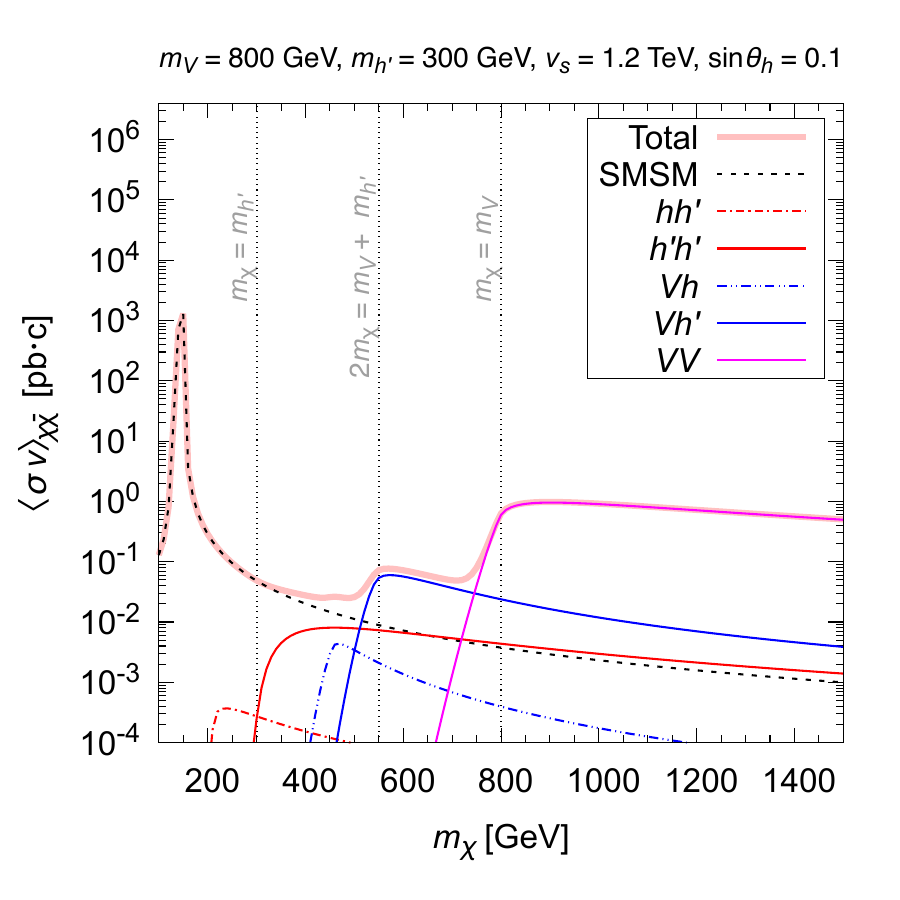}
    \includegraphics[width=0.45\linewidth]{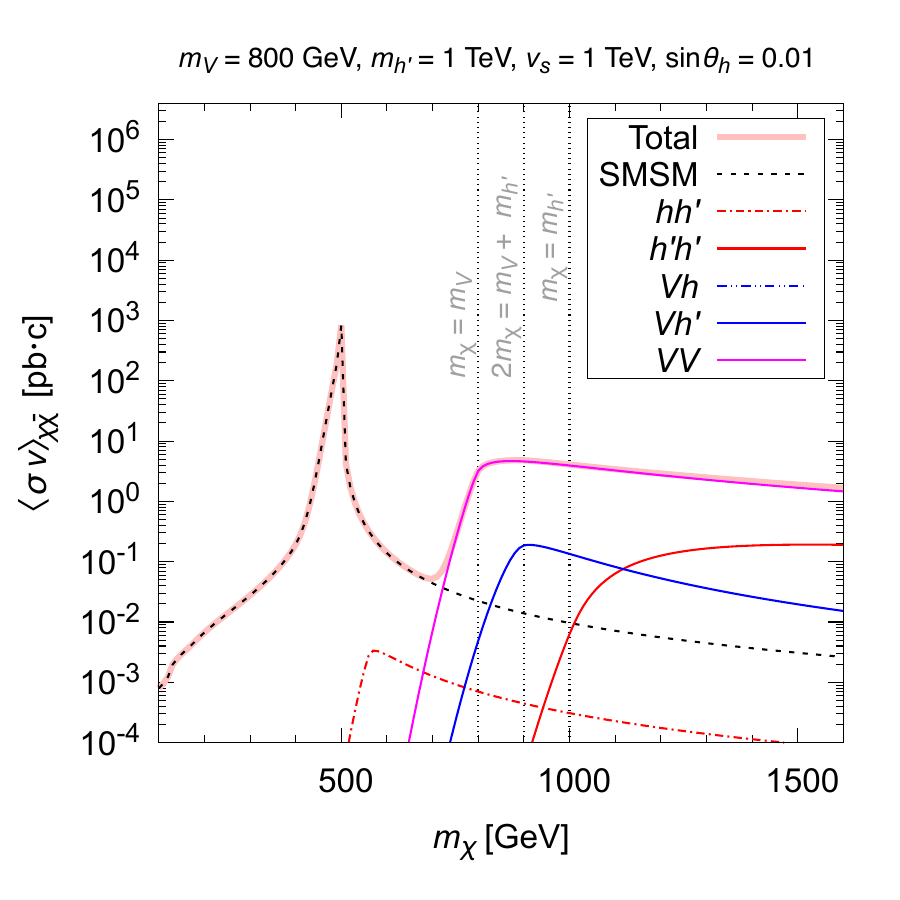}
    \caption{ The thermally averaged annihilation cross section for the pNG DM for $m_\chi/T = 25$. The dashed, dash-dotted, and double dashed curves are for $\chi\bar{\chi} \to \text{SMSM}$, $\chi\bar{\chi} \to hh'$, and $\chi\bar{\chi} \to Vh$, respectively. They are proportional to $s_\theta^2$. 
    The magenta, blue, and red curves are for $\chi \bar{\chi} \to VV$, $\chi \bar{\chi} \to Vh'$, and $\chi \bar{\chi} \to h'h'$, respectively. The total cross sections are shown by the thick-pink curves. The values of $m_V, m_{h'}, v_s$, and $\sin\theta_h$ are shown at the top of each panel. 
    }
    \label{Fig:sigmav-chichibar}
\end{figure}

Figure~\ref{Fig:sigmav-chichibar} shows 
the thermally-averaged annihilation cross section of pNG DM as a function of pNG DM mass. Other parameters are shown on the top of each panel. Here we take the temperature of the thermal bath in the early universe $T$ as $m_\chi/T = 25$, which is a typical value for the freeze-out. 
We take the same parameter set for the top panels except for $\sin\theta_h$. It is clearly shown that the cross sections of the processes with SM particles in the final states are suppressed by $s_\theta^2$, while the cross sections of $\chi \bar{\chi} \to VV, Vh'$ are insensitive to the choice of $\sin\theta_h$. Once these channels open, $\theta_h$ is not essential to determine the relic abundance for the pNG DM. 
The effect of $v_s$ can be seen by comparing the top-left and bottom-left panels, in which $v_s = 400$~GeV and 1.2~TeV, respectively, and the other parameters are the same as each other. In contrast to $\theta_h$, the value of $v_s$ changes all channels. In the following analysis, we choose $v_s$ so as to obtain the measured value of the DM energy density. 
In the bottom-right panel, $h'$ is heavier than $V$. In this case, $\chi \bar{\chi} \to Vh'$ cannot be the dominant annihilation processes. This channel is essential to produce $V$ for $m_V > m_\chi$ as we will discuss below, and the relation between $m_V$ and $m_{h'}$ can change the relic abundance of $V$.

\subsection{Number changing processes for the vector DM}\label{sec:V-ann}

Next, we discuss number changing processes for the vector DM.
There are annihilation processes of a pair of $V$ particles into SM fermions, SM gauge bosons, and CP-even scalars ($hh,hh',h'h')$ as in the case for the $\chi \bar{\chi}$ annihilation channels. 
The corresponding Feynman diagrams are obtained by replacing $\chi$ and $\bar{\chi}$ with $V$ in Figs.~\ref{Fig:chi_SM_Diagram} and \ref{Fig:chi_Higgs_Diagram}. The cross sections of these processes, except for $h'h'$, are suppressed by $s_\theta^2$.
A conversion process, $VV\to\chi\bar{\chi}$, also exist as shown in Fig.~\ref{Fig:ConversionDiagram}. Its cross section is not suppressed by the small $\theta_h$.

While the pNG DM changes its number density via annihilation processes, the number density of the vector DM can change by semi-annihilation processes, $V \chi \to h \chi, h'\chi  $ and $V \bar{\chi} \to h \bar{\chi}, h'\bar{\chi}$, which are shown in Fig.~\ref{Fig:SemiAnniDiagram}.
These processes reduce the number of vector DM particles by one while leaving the number of pNG DM particles unchanged.
The cross section of $V\chi\to h \chi$ is suppressed by $s_\theta^2$, 
while $V\chi\to h' \chi$ is not.

The number changing processes for $V$ and their $s_\theta$ dependence are summarized in the third and fourth columns in Table~\ref{tab:ann-processes}. As in the case of the $\chi \bar{\chi}$ annihilation processes, $s$-channel processes can overcome the suppression by small $\theta_h$ for $m_V \simeq m_h/2, m_{h'}/2$ by the resonance enhancement.
In the table, we do not show $V \to \chi \bar{\chi}$, which also change the number of $V$. If this decay channel opens, the number density of $V$ is negligible compared to that of the pNG DM. Since we focus on the two-component scenario, we assume $m_V < 2 m_\chi$ to forbid the decay channel kinematically and do not show it in Table~\ref{tab:ann-processes}.

\subsection{Boltzmann equation}\label{sec:boltzmann-eq}

We discuss the evolution of $n_\chi$, $n_{\bar{\chi}}$, and $n_V$.
We include the relevant processes discussed in Secs.~\ref{sec:pNG-ann} and \ref{sec:V-ann}. 
Since all the processes are CP invariant at the tree level, we assume $n_{\bar{\chi}} = n_\chi$ in the following analysis 
and calculate the sum of the number density of the pNG DM, 
$n_{\chi + \bar{\chi}} \equiv n_\chi + n_{\bar{\chi}}$,
instead discussing $n_\chi$ and $n_{\bar{\chi}}$ separately. 
The Boltzmann equations for DM number densities are given by 
\begin{align}
    \dot{n}_{\chi + \bar{\chi}} + 3 H n_{\chi + \bar{\chi}}
    = &
    - \frac{1}{2} \langle \sigma_{\chi \bar{\chi} \to \mathcal{BB}} v \rangle
    (n_{\chi + \bar{\chi}}^2 - (n_{\chi + \bar{\chi}}^\mathrm{eq})^2)
    \nonumber\\ 
    &- 
    \frac{1}{2}
    \langle \sigma_{\chi \bar{\chi} \to VV} v \rangle
    \left(
        n_{\chi + \bar{\chi}}^2 
        - 
        \left(\frac{n_V}{n_V^\mathrm{eq}}\right)^2 (n_{\chi + \bar{\chi}}^\mathrm{eq})^2
    \right)
    \nonumber\\ &-
    \frac{1}{2} \sum_{S=h,h'} 
    \langle \sigma_{\chi \bar{\chi} \to VS} v \rangle
    \left(
        n_{\chi + \bar{\chi}}^2 - \frac{n_V}{n_V^\mathrm{eq}} (n_{\chi + \bar{\chi}}^\mathrm{eq})^2
    \right),
    \label{Eq:2DM_Boltzmann_chi+chidagger}
    \\
    \dot{n}_V + 3 H n_V
    = \nonumber
    &- \langle \sigma_{VV \to \mathcal{BB}} v \rangle
    (n_V^2 - (n_V^\mathrm{eq})^2)
    \\ \nonumber
    &- 
    \langle \sigma_{VV \to \chi \bar{\chi}} v \rangle
    \left(
        n_{V}^2
        - 
        \left(\frac{n_{\chi +\bar{\chi}}}{n_{\chi + \bar{\chi}}^\mathrm{eq}}\right)^2 (n_V^\mathrm{eq})^2
    \right)
    \\ \nonumber 
    &-
    \sum_{S=h,h'} 
    \langle \sigma_{VS \to \chi \bar{\chi} } v \rangle
    \left(
        n_V n_S^\mathrm{eq} 
        -
        \left(\frac{n_{\chi +\bar{\chi}}}{n_{\chi + \bar{\chi}}^\mathrm{eq}}\right)^2 
        n_V^\mathrm{eq}  n_S^\mathrm{eq} 
    \right)
    \\ &-
    \sum_{S=h,h'} 
    \langle \sigma_{V \chi \to S \chi} v \rangle
    \left(
        n_V n_{\chi + \bar{\chi}} - \frac{n_{\chi + \bar{\chi}}}{n_{\chi + \bar{\chi}}^\mathrm{eq}} n_V^\mathrm{eq} n_{\chi + \bar{\chi}}^\mathrm{eq}
    \right)
,    \label{Eq:2DM_Boltzmann_V} 
\end{align}
where 
$n_{X}^\text{eq}$ is the number density if particle $X$ were in the thermal bath, $S$ stands for $h$ and $h'$,
and $\mathcal{B}$ stands for all the particles in the thermal bath, namely the SM particles and $h'$. 
Because only the pNG DM is charged under the remaining $U(1)_D$ global symmetry, number changing processes for the pNG DM is a pair annihilation of $\chi$ and $\bar{\chi}$. 

Instead of solving for $n_{\chi+\bar{\chi}}$ and $n_V$ directly, we calculate yields, $Y_{\chi+\bar{\chi}} = n_{\chi+\bar{\chi}}/s$ and $Y_V = n_V/s$, where $s$ is the entropy density.

\subsection{Yield evolution for $m_\chi < m_V$}
\label{Subsec:case1}

We first consider the case for $m_\chi<m_V$, in which $V$ can be produced through $\chi\bar{\chi}\to Vh'$ and $\chi\bar{\chi}\to Vh$.
For $m_V>2m_\chi$, the decay $V\to\chi\bar{\chi}$ is kinematically allowed, and the model reduces to a single-component DM scenario. 
As we mentioned at the beginning of Sec.~\ref{sec:relic}, we focus on the two-component scenario, and thus we discuss for $m_\chi<m_V<2m_\chi$.

\begin{figure}[tbp]
    \centering
    \includegraphics[width=0.45\linewidth]{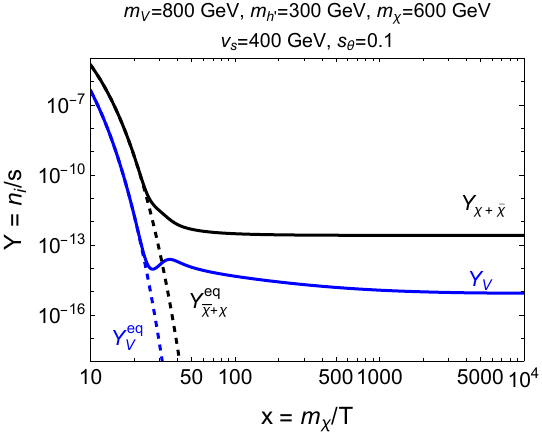}
    \includegraphics[width=0.45\linewidth]{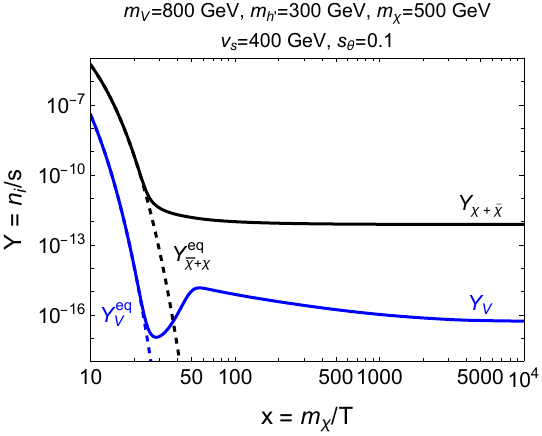}
    \caption{ 
    The time evolution of the yields for the pNG DM and vector DM for $m_\chi < m_V < 2 m_\chi$. 
    The solid blue and black curves are for $Y_V$ and 
    $Y_{\chi + \bar{\chi}}$, respectively.  
    The dashed curves indicate equilibrium values of each yield.
    The values of $m_{V}, m_{h'}, m_{\chi}, v_{s}$, and $s_{\theta}$ are shown at the top of each panel. In both panels, we take $m_V=800$~GeV, $m_{h'}=$300~GeV, $v_s =400$~GeV, and $s_\theta=0.1$. The left (right) panel is for $m_{\chi}=600$~GeV (500~GeV).
    }
    \label{Fig:yield_1}
\end{figure}

Figure~\ref{Fig:yield_1} shows the yields as functions of $x = m_\chi/T$. We take $m_{\chi}=600$~GeV in the left panel, while $m_{\chi}=500$~GeV in the right panel. The other parameters are the same as those of the top-left panel in Fig.~\ref{Fig:sigmav-chichibar}. The parameters are shown at the top of each panel.
Naively, one would expect the heavier DM component $V$ to decouple from the thermal bath earlier than $\chi$. However, Fig.~\ref{Fig:yield_1} shows that the decoupling of $\chi$ and $V$ from the thermal bath happens almost simultaneously.  This is because the semi-annihilation processes, $\chi \bar{\chi} \leftrightarrow VS$ keeps $V$ in the thermal bath as long as $\chi$ is in the thermal bath. Consequently, both components depart from their equilibrium at the approximately same time, around $x \simeq 25$.

Following the departure from the equilibrium, $Y_V$ starts to increase via $\chi\bar{\chi} \to VS$. This increasing in $Y_V$ after thermal decoupling is known as the bouncing effect~\cite{Katz:2020ywn,Ho:2022erb,Ho:2022tbw,Puetter:2022ucx,DiazSaez:2023wli,Abe:2024lzj}. This behavior can be understood from the kinematics of the reactions. When $2m_\chi > m_V + m_S$, $\chi\bar{\chi} \to VS$ is kinematically allowed, whereas the back reaction requires thermal energy and is therefore suppressed as the temperature decreases. In the left panel of Fig.~\ref{Fig:yield_1}, both $\chi\bar{\chi} \to Vh$ and $\chi\bar{\chi} \to Vh'$ are kinematically open. Since $\chi \bar{\chi} \to Vh$ is suppressed by $s_\theta^2$, $\chi \bar{\chi} \to Vh'$ dominates the production of $V$.
In contrast, in the right panel, $\chi \bar{\chi} \to Vh'$ is kinematically closed at low temperatures, and $V$ is produced predominantly through $\chi \bar{\chi} \to Vh$. The $s_\theta^2$ suppression of this channel leads to a lower peak in $Y_V$ than in the left panel.

The subsequent decrease in $Y_V$ is driven by the difference in the velocity dependence of the production and depletion processes rates for $V$. The production process $\chi\bar{\chi} \to VS$ is $p$-wave suppressed and thus becomes less efficient as $x$ increases. In contrast, the depletion process $\chi V \to \chi S$ is $s$-wave dominated, and its cross section becomes independent of $x$ at large $x$. Around $x = 50$, the depletion rate overtakes the production rate, and $Y_V$ begins to decrease. This decrease continues until cosmic expansion renders the depletion process inefficient. As a result, $Y_V$ becomes almost constant for $x \gtrsim 10^4$.
The enhancement of the $V$ abundance is essential for the direct detection of $V$ as we demonstrate in Sec.~\ref{Sec:direct_detection}.

\subsection{Yield evolution for $m_V < m_\chi$}\label{sec:Y-for-mV<mchi}

 Next, we consider the case for $m_V<m_\chi$. A characteristic feature of this regime, comparing to the case for $m_V > m_\chi$, is that the pNG DM and vector DM freeze out independently at $m_\chi/T \simeq 25$ and $m_V/T \simeq 25$, respectively. Therefore, the heavier component $\chi$ decouples from the thermal bath before the lighter component $V$. This is because, the reactions linking the two components, such as $\chi \bar{\chi} \leftrightarrow VS$, are inefficient.

 The main annihilation channel of the pNG DM is $\chi \bar{\chi} \to VV$ as shown in Fig.~\ref{Fig:sigmav-chichibar}. Once the process $\chi \bar{\chi} \to VV$ becomes inefficient due to the expansion of the universe, $\chi\bar{\chi} \to VS$ is also negligible because $\expval{\sigma v}_{\chi\bar{\chi} \to VV} > \expval{\sigma v}_{\chi\bar{\chi} \to VS} $. As a result,  the chemical potential of $\chi$ is unrelated to that of $V$ after the process $\chi \bar{\chi} \to VV$ decoupled. When $\chi \bar{\chi} \to VV$ decouples from the thermal bath, $V$ can still be thermalized via $VV \to \mathcal{B}\mathcal{B}$. Therefore, the decoupling of $\chi$ and $V$ from the thermal bath can happen in different time. 

 The main annihilation channel of $V$ is $VV \to \mathcal{B}\mathcal{B}$. Other annihilation channels are kinematically forbidden or suppressed by the small number density of $\chi$. 
 Note that $Vh' \to \chi \bar{\chi}$ is ineffective because it is suppressed by the number density of $h'$ even if $m_V + m_{h'} > 2 m_{\chi}$. 
 
\begin{figure}[tbp]
    \centering
    \includegraphics[width=0.45\linewidth]{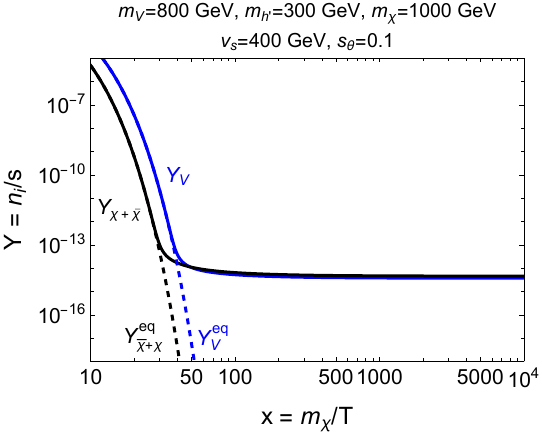}
    \includegraphics[width=0.45\linewidth]{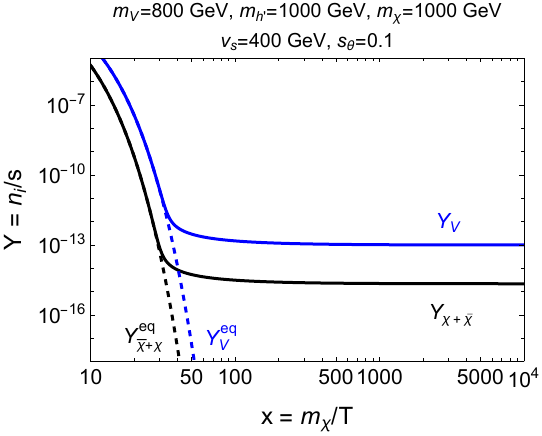}
    \caption{ 
    Time evolution of yields for the pNG DM and vector DM for $m_V < m_\chi$. 
    The solid blue and black curves are for $Y_V$ and 
    $Y_{\chi + \bar{\chi}}$, respectively.  
    The dashed curves indicate equilibrium values of each yield. The values of $m_{V}, m_{h'}, m_{\chi}, v_{s}$, and $s_{\theta}$ are shown at the top of each panel. In both panels, we take $m_V = 800$~GeV, $m_\chi = 1000$~GeV, $v_s = 400$~GeV, and $s_\theta = 0.1$. The left (right) panel is for $m_{h'} = 300$~GeV ($1000$~GeV).
    }
    \label{Fig:yield_2}
\end{figure}

 Focusing on the main annihilation channels, we can simplify the Boltzmann equations given in Eqs.~\eqref{Eq:2DM_Boltzmann_chi+chidagger} and \eqref{Eq:2DM_Boltzmann_V} as
\begin{align}
    \dot{n}_{\chi+\bar{\chi}}+3Hn_{\chi+\bar{\chi}}
    &\simeq -\frac{1}{2}
    \langle\sigma_{\chi\bar{\chi}\to VV}v\rangle
    \qty(n_{\chi+\bar{\chi}}^2- \qty(\frac{n_V}{n_V^\text{eq}})^2 (n_{\chi+\bar{\chi}}^{\mathrm{eq}})^2),
    \label{eq:simplified-Boltzmann-eq-for-chi}
    \\
    \dot{n}_V+3Hn_V
    &\simeq -\expval{\sigma_{VV\to \mathcal{B}\mathcal{B}}v}
    \qty( n_V^2-(n_V^{\mathrm{eq}})^2 ).
\end{align}
Therefore, the number densities of each DM component develop independently from each other. 
We verify this discussion by solving Eqs.~\eqref{Eq:2DM_Boltzmann_chi+chidagger} and \eqref{Eq:2DM_Boltzmann_V} numerically. 
The result is shown in Fig~\ref{Fig:yield_2}.
The left (right) panel is for $m_{h'} < m_V$ ($m_{h'} > m_V$). 
As expected, the yields of $\chi+\bar{\chi}$ and $V$ evolve independently.  
The heavier DM, namely $\chi$, decouples from the thermal bath earlier than $V$. 
In contrast to the case for $m_V > m_\chi$,  we do not find the bouncing effect.

The numerical result implies that $V$ remains in thermal bath during the freeze-out of $\chi$.
It allows us to replace $n_V$ with $n_V^\text{eq}$ in Eq.~\eqref{eq:simplified-Boltzmann-eq-for-chi}. 
Then, the two Boltzmann equations are totally independent from each other, and 
we can solve each equation separately.
As a result, we find that
\begin{align}
    \Omega_{\chi+\bar{\chi}} h^2
    \simeq
    0.12 
    \times
    \frac{1~\mathrm{pb}\cdot c}
    {\langle \sigma_{\chi \bar{\chi} \to VV} v \rangle/2},
    \quad
    \Omega_V h^2
    \simeq
    0.12 
    \times
    \frac{1~\mathrm{pb}\cdot c}{\langle \sigma_{VV \to \mathcal{B}\mathcal{B}} v \rangle}.
\end{align}
Using this approximation, we can estimate the DM energy density fraction, $\xi_i = \Omega_i / (\Omega_{\chi + \bar{\chi}} + \Omega_V)$, as
\begin{align}
\xi_{\chi +\bar{\chi}} 
\simeq 
\frac{\expval{\sigma_{V V \to \mathcal{B}\mathcal{B}}v}
}{
\frac{1}{2}\expval{\sigma_{\chi \bar{\chi} \to V V} v}+\expval{\sigma_{V V \to \mathcal{B}\mathcal{B}}v}
} 
,\quad 
\xi_{V}
\simeq 
\frac{\frac{1}{2}\expval{\sigma_{\chi\bar{\chi} \to VV}v}
}{
\frac{1}{2}\expval{\sigma_{\chi \bar{\chi} \to V V} v}+\expval{\sigma_{V V \to \mathcal{B}\mathcal{B}}v}
} 
.
\label{eq:xi_chi-and-xi_V}
\end{align}
The analytical expressions for these cross sections are given in Appendix~\ref{app:annihilation}.

Using Eq.~\eqref{eq:xi_chi-and-xi_V}, we can understand the ratio of the energy densities of the pNG DM and the vector DM. 
For $m_{h'} < m_V$, the main annihilation channel of $V$ is $VV \to h'h'$ because other channels are suppressed by $s_\theta^2$. As a result, $\expval{\sigma_{V V \to \mathcal{B}\mathcal{B}} v}$ is well approximated by $\expval{\sigma_{V V \to h'h'} v}$. 
Since both 
$\sigma_{V V \to h'h'}$ and $\sigma_{\chi\bar{\chi}\to VV}$ do not suffer from the small $s_\theta^2$ suppression, these two annihilation cross sections can be the same order, leading to $\xi_V \sim \xi_{\chi+\bar{\chi}}$.
Thus, pNG DM and vector DM can coexist with comparable abundances if $m_V > m_{h'}$. 
Note that the vector DM behaves as secluded DM if $V$ mainly annihilates through $VV\to h'h'$.
For $m_V < m_{h'}$, 
$V V \to h'h'$ is kinematically forbidden and 
$\expval{\sigma_{V V \to \mathcal{B}\mathcal{B}} v}$ is suppressed by $s_\theta^2$, 
resulting in $\xi_{\chi+\bar{\chi}}\sim\mathcal{O}(s_\theta^2)$ and $\xi_V\sim 1$. 
Thus, in this regime, the model behaves as a single-component Higgs portal vector DM. 
An exception happens for $m_V \simeq m_{h'}/2$ because of the $s$-channel resonance in the $VV$ annihilation cross section due to the $h'$ exchange in the $s$-channel.
Therefore, most of this parameter region, except for $m_{V} \simeq m_{h'}/2$, is excluded by direct detection experiments, as we show in Sec~\ref{Sec:direct_detection}.

\subsection{Relic abundance constraint}
\label{Sec:relic_constraint}

Now we turn to the parameter space consistent with the  measured value of the DM energy density $(\Omega_{\chi+\bar{\chi}}+\Omega_V)h^2=0.12$~\cite{1807.06209}.
As discussed above, $v_s$ affects all annihilation cross sections. 
Thus, we determine $v_s$ to obtain the correct relic density in the following analysis. 

\begin{figure}[tbp]
    \centering
    \includegraphics[width=0.47\linewidth]{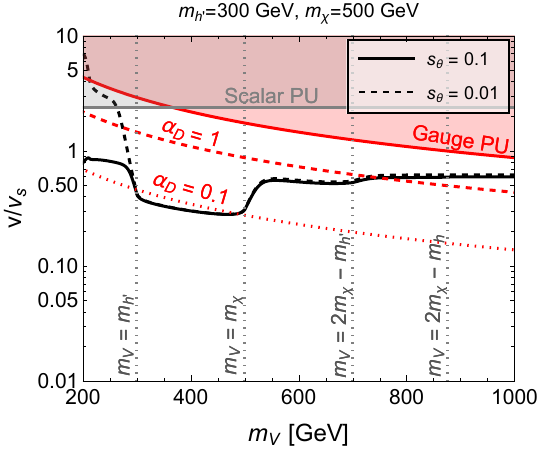}
    \includegraphics[width=0.47\linewidth]{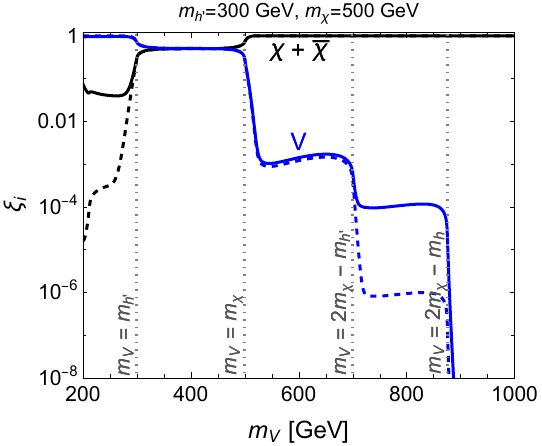}
    \caption{
    \emph{Left:} The values of $v/v_s$ that reproduce $(\Omega_{\chi +\bar{\chi}} + \Omega_V)h^2 = 0.12$ as a function of $m_V$. Here, we take $m_{h'}=300$~GeV and  $m_\chi=500$~GeV.
    The black-solid and black-dashed curves correspond to $s_\theta=0.1$ and $0.01$, respectively. The red and gray shaded regions are excluded by the PU bound on the gauge and scalar coupling, respectively. The red dashed and dotted curves correspond to $\alpha_D=1$ and $0.1$, respectively.
    \emph{Right:} The corresponding DM energy density fractions $\xi_{\chi+\bar{\chi}}$ (black) and $\xi_V$ (blue) as functions of $m_V$. The solid and dashed curves correspond to $s_\theta=0.1$ and $0.01$, respectively. In both panels, the gray dotted vertical lines mark the kinematic thresholds.
    }
    \label{Fig:Omega_012_parameter_mhp300}
\end{figure}

The dominant annihilation channels that determine the relic abundance depend on the mass spectrum. Thus, the mass ordering among $m_V$, $m_\chi$, and $m_{h'}$ plays an important role in determining $v_s$.
In the following, we examine each mass ordering.
We start by discussing the case where $m_\chi > m_{h'}$. In Fig.~\ref{Fig:Omega_012_parameter_mhp300}, the left panel shows the value of $v_s$ that reproduce the right amount of the DM energy density, while the right panel shows the energy fractions of two DM components.

For $m_V < m_{h'} < m_\chi$, 
the relic abundance of the pNG DM and $V$ is determined by $\chi \bar{\chi} \to VV, h'h'$ and $VV \to \text{SM}\text{SM}$, leading to $s_\theta$ dependence. Smaller $s_\theta$ requires larger coupling of $V$ to SM particles, corresponding to small $v_s$. Smaller $v_s$ leads to a larger value for the gauge coupling, which is eventually excluded by the PU bound on $g_D$, as shown in the left panel in Fig.~\ref{Fig:Omega_012_parameter_mhp300}. 
The right panel shows that $V$ constitutes of the dominant component of DM in this region, and thus the parameter space tends to be excluded by the DM direct detection experiments, as we discuss in Sec.~\ref{Sec:direct_detection}.

For $m_{h'} < m_V < m_\chi$, $V$ mainly annihilates via $VV \to h'h'$, and its relic abundance is independent of $s_\theta$. Consequently, $v_s$ can be larger than $v$, keeping the gauge coupling small ($\alpha_D < 0.1$) as shown in the left panel. 
The different DM components also have comparable abundances, as shown in the right panel. In this mass range, their relative abundances are determined by the ratio of annihilation cross sections, as discussed in Sec.~\ref{sec:Y-for-mV<mchi}.

For $m_{h'} < m_\chi < m_V$, the pNG DM is the dominant component of DM. 
Its relic abundance is determined by $\chi \bar{\chi} \to h'h'$ and is almost independent of $m_V$. 
The abundance of $V$ is determined by the bouncing process $\chi \bar{\chi} \to V S$. 
The right panel of Fig.~\ref{Fig:Omega_012_parameter_mhp300} clearly shows the impact of the bouncing effect. For $m_V < 2 m_\chi - m_{h'}$, both $\chi \bar{\chi} \to V h'$ and $\chi \bar{\chi} \to V h$ contribute to the bouncing effect. As a result, $V$ accounts for approximately $\mathcal{O}(0.1)$\% of the total DM energy density. In this mass range, the result is almost independent of $s_\theta$ because the dominant bouncing process, $\chi \bar{\chi} \to V h'$, is insensitive to $s_\theta$ for the small $\theta_h$ regime.
For $2 m_\chi - m_{h'} < m_V < 2 m_\chi - m_h$, the bouncing process $\chi \bar{\chi} \to V h'$ is kinematically forbidden and only $\chi \bar{\chi} \to V h$ contributes to increasing the number density of $V$. 
However, its cross section is suppressed by $s_\theta^2$, resulting in a small $\xi_V$. For $2 m_\chi - m_{h} < m_V$, both bouncing processes are kinematically forbidden, while a depletion
process $\chi V \to \chi h'$ is open. This leads to a negligible $\xi_V$.
In this region, the model is effectively equivalent to the single-component DM consisting only of  the pNG DM.

\begin{figure}[tbp]
    \centering
    \includegraphics[width=0.47\linewidth]{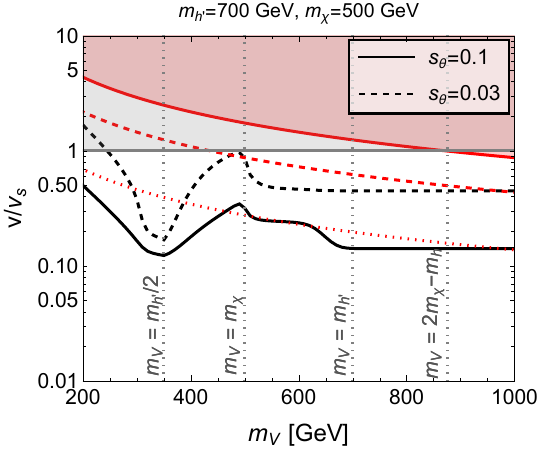}
    \includegraphics[width=0.47\linewidth]{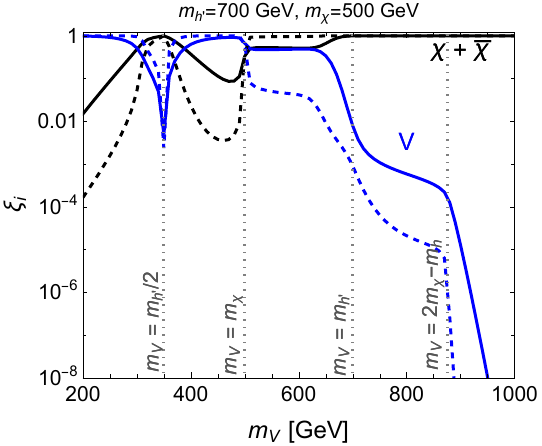}
    \caption{
    Similar to Fig.~\ref{Fig:Omega_012_parameter_mhp300} but with $m_{h'}=700$~GeV.
    }
    \label{Fig:Omega_012_parameter_mhp700}
\end{figure}

Now we turn to the case where $m_{h'} > m_\chi$.
For illustration, we take $m_{h'} = 700$~GeV and $m_{\chi}=500$~GeV. The result is shown in Fig.~\ref{Fig:Omega_012_parameter_mhp700}. 
For $m_V < m_\chi < m_{h'}$, a pair of $\chi$ and $\bar{\chi}$ annihilates into $VV$ without suppression by  small $s_\theta$. In contrast, all the $V$ annihilation channels are proportional to $g_D^4 s_\theta^2$. 
Thus, the dominant DM component is $V$, and obtaining the correct relic abundance requires larger $s_\theta$ or larger $g_D$, as shown in the left panel. An exception occurs near the $s$-channel resonance of $h'$ at $m_V \simeq m_{h'}/2$, in which the pNG DM becomes the dominant DM component.

For $m_{\chi} < m_V < m_{h'}$, the main pNG annihilation process is $\chi \bar{\chi} \to \mathcal{B} \mathcal{B}$, which is suppressed by $s_\theta^2$, while the main $V$ annihilation process, $VV \to \chi \bar{\chi}$, is not suppressed by $s_\theta$. 
As a result, $\xi_V$ becomes small as $s_\theta$ decreases, as be seen from the right panel of Fig.~\ref{Fig:Omega_012_parameter_mhp700}. 
However, the relative abundances of the DM components strongly depend on the cross sections of their main annihilation processes. We find that $\xi_{\chi+\bar{\chi}}$ can be of the same order as $\xi_V$ for $s_\theta \simeq \mathcal{O}(0.1)$.

For $m_{\chi} < m_{h'} < m_V$, the vector DM annihilates without being suppressed by $s_\theta$, 
while the annihilation cross section of pNG DM is suppressed by $s_\theta^2$. 
As a result, the pNG DM constitutes the dominant DM component. 
In this mass range, the bouncing effect proceeds via $\chi \bar{\chi} \to Vh$, rather than $\chi \bar{\chi} \to Vh'$, and is suppressed by small $s_\theta$. 
Thus, $\xi_V$ depends on $s_\theta$. We find that $\xi_V \simeq \mathcal{O}(0.1)$\% 
for $s_\theta \simeq \mathcal{O}(0.1)$ and $\alpha_D < 0.1$.

The parameters and the corresponding DM energy density fractions provide the basis for the direct detection analysis in Sec.~\ref{Sec:direct_detection}.

\begin{figure}[tbp]
    \centering
    \includegraphics[width=0.47\linewidth]{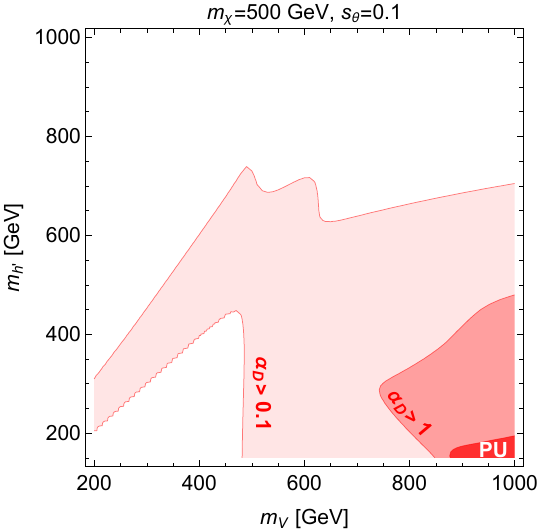}
    \includegraphics[width=0.47\linewidth]{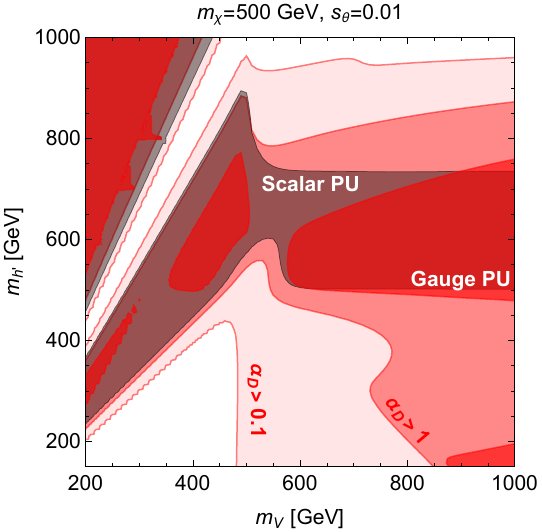}
    \caption{
    The gauge coupling and the PU bounds in the $(m_V,m_{h'})$ plane for $m_\chi=500$~GeV, with $s_\theta=0.1$ (left) and $0.01$ (right). At each point, $v_s$ is chosen to obtain the right amount of the DM relic abundance. The light and intermediate red shadings indicate $\alpha_D>0.1$ and $\alpha_D>1$, respectively. The darker red and gray regions are excluded by the PU bounds on the gauge and scalar couplings, respectively.
    }
    \label{Fig:PU_summary}
\end{figure}
 In the preceding analysis, we considered two benchmark values of $m_{h'}$, $m_{h'}=$300~GeV and 700~GeV,  
 and found that some parameter points are excluded by the PU bound. 
 We now extend our analysis by varying $m_{h'}$ to identify the parameter space that satisfies the PU bounds.
 Figure~\ref{Fig:PU_summary} shows the results for $s_\theta =0.1$ and $0.01$. 
 Here, the value of $v_s$ is determined at each point in the figure so as to reproduce the correct relic abundance.
 We find that the PU bounds are more restrictive for smaller values of $s_\theta$.
If $h'$ is lighter than both $V$ and $\chi$, then both the $VV$ and $\chi \bar{\chi}$ annihilation cross sections are unsuppressed by $s_\theta$. Otherwise, at least one of these cross sections is suppressed by $s_\theta$, and either small $v_s$ or large $\alpha_D$ is required to achieve the desired annihilation cross section. Consequently, the PU bounds need to be considered when either $m_{h'} > m_V$ or $m_{h'} > m_\chi$ is satisfied.
An exception occurs at $m_V\simeq m_{h'}/2$, where the $s$-channel resonance mediated by $h'$ enhances the annihilation cross section. This resonant enhancement allows the desired annihilation cross section to be achieved with small gauge coupling, thereby evading the PU bounds.

\section{Direct detection} \label{Sec:direct_detection}

In this section, we discuss direct detection constraints and prospects for the two-component DM scenario, taking into account the contributions of both DM components.

\begin{figure}[tbp]
    \centering
    \includegraphics[width=0.48\linewidth]{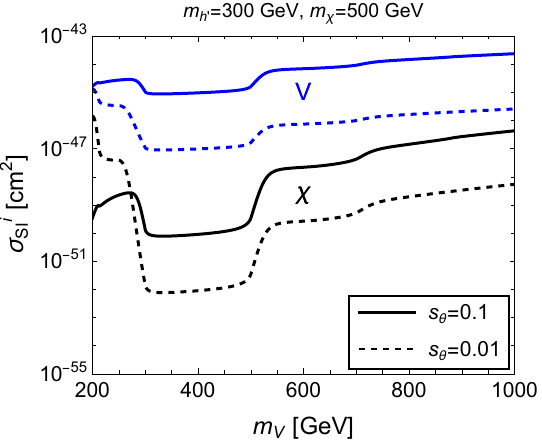}
    \caption{
    The black (blue) curves correspond to $\sigma_{\mathrm{SI}}^\chi$ ($\sigma_{\mathrm{SI}}^V$). 
    The solid (dashed) curves are for $s_\theta = 0.1$ ($0.01$). 
    Here, we take $m_\chi=500$~GeV, $m_{h'}=300$~GeV, and the value of $v_s$ is chosen to obtain the right amount of the DM relic abundance, and its value is shown in Fig.~\ref{Fig:Omega_012_parameter_mhp300}.
    }
    \label{Fig:cross_section}
\end{figure}

We first show the values of $\sigma_{\text{SI}}^V$ and $\sigma_\text{SI}^\chi$ discussed in Sec.~\ref{subsec:DM-N-scatt}.
We choose $m_{h'}$ = 300~GeV and $m_\chi=500$~GeV for illustration, and determine $v_s$ so as to obtain the correct relic abundance\ as shown in Fig.~\ref{Fig:Omega_012_parameter_mhp300}. 
The result is shown in Fig.~\ref{Fig:cross_section}.
The value of $\sigma_\mathrm{SI}^\chi$ is smaller than that of $\sigma_\mathrm{SI}^V$ due to the loop suppression. 
Both $\sigma_\mathrm{SI}^V$ and $\sigma_\mathrm{SI}^\chi$ are proportional to $s_\theta^2$.
Smaller values of $s_\theta$ are required to evade the constraints from the direct detection experiments, whereas too small $s_\theta$ conflicts with the PU bounds, as shown in Fig.~\ref{Fig:PU_summary}.

These $\sigma_\text{SI}^V$ and $\sigma_\text{SI}^\chi$ cannot be directly compared with the upper bound obtained by the direct detection experiments, as discussed in Sec.~\ref{subsec:DM-N-scatt}. 
Following Refs.~\cite{Herrero-Garcia:2017vrl,Cao:2007fy,Abe:2019zhx}, we evaluate the direct detection constraints and prospects in our two-component DM scenario using the following condition,\footnote{Multiplying both sides of the inequality by $m_{\mathrm{DM}}$, we can rewrite the right-hand side as $ \sum_i \sigma_{\mathrm{SI}}^i n_i/n_{\mathrm{DM}}$, where $n_i=\rho_i/m_i$ and $n_{\mathrm{DM}}=\rho_{\mathrm{DM}}/m_{\mathrm{DM}}$. Thus, this condition is equivalent to comparing the sum of the SI cross sections of the each DM component, weighted by the corresponding number density ratios, with the experimental limit. Note that recoil energy spectra are insensitive to the DM mass for $m_\text{DM} \gtrsim 200$~GeV. This prescription differs from that adopted in previous study~\cite{Abe:2022mlc}, where the SI cross sections are weighted by the relic abundance fractions, $\xi_i$.}
\begin{align}
    \frac{\sigma_\mathrm{SI}^{\mathrm{exp}}(m_\mathrm{DM})}{m_\mathrm{DM}}
    <
    \frac{\sigma_\mathrm{SI}^V}{m_V}\xi_V
    +
    \frac{\sigma_\mathrm{SI}^\chi}{m_\chi}\xi_{\chi + \bar{\chi}}
    =
    \sum_i\frac{\sigma_\mathrm{SI}^i}{m_i}\xi_i,
\end{align}
where 
$\sigma_\mathrm{SI}^{\mathrm{exp}}(m_\mathrm{DM})$
is the upper bound on the SI cross section reported by the direct detection experiments as a function of the DM mass, $m_\text{DM}$.
We apply the 90\% CL upper limit reported by the LZ experiment~\cite{LZ:2024zvo} and the projected sensitivity of the XLZD experiment for an exposure of $200~\mathrm{t\cdot yr}$~\cite{XLZD:2024nsu}.
For $m_\mathrm{DM}\gtrsim200~\mathrm{GeV}$, these experimental limits can be approximately expressed as
\begin{align}
    \frac{\sigma_\mathrm{SI}^{\mathrm{exp}}(m_\mathrm{DM})}{m_\mathrm{DM}}
    \simeq
    \begin{cases}
        3\times10^{-50}~\mathrm{cm^2/GeV}
        \quad &\text{(LZ~\cite{LZ:2024zvo})},\\
        3\times10^{-51}~\mathrm{cm^2/GeV}
        \quad &\text{(XLZD~\cite{XLZD:2024nsu})}.
    \end{cases}
\end{align}
Since $\sigma_\mathrm{SI}^{\mathrm{exp}}(m_\mathrm{DM})/m_\mathrm{DM}$ is almost constant in this mass regime, we do not need to specify $m_\mathrm{DM}$ as long as both DM components satisfy $m_i\gtrsim200~\mathrm{GeV}$.

\begin{figure}[tbp]
    \centering
    \includegraphics[width=0.48\linewidth]{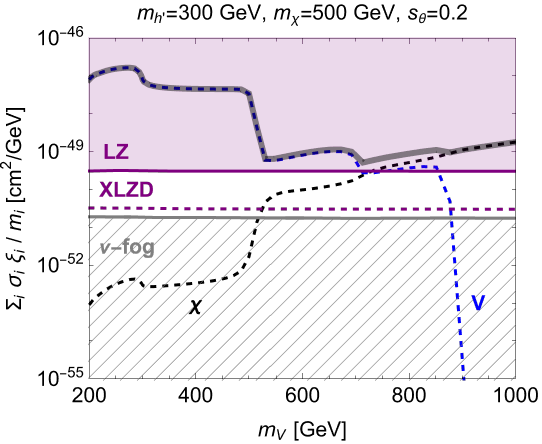}
    \includegraphics[width=0.48\linewidth]{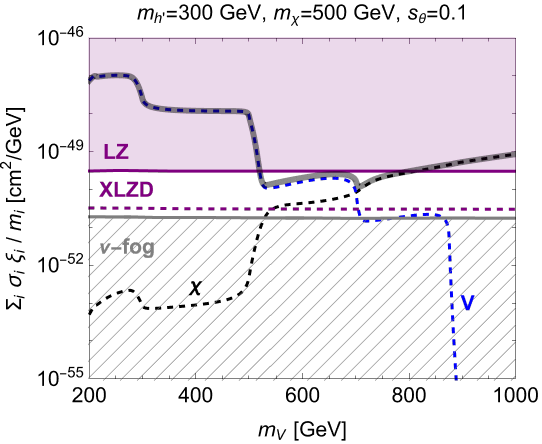}
    \includegraphics[width=0.48\linewidth]{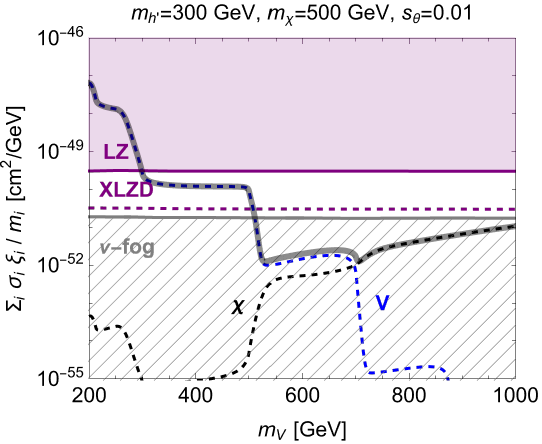}
    \includegraphics[width=0.48\linewidth]{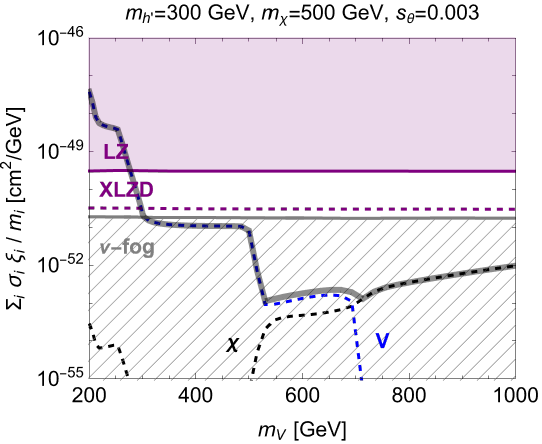}
    \caption{The quantity $\sum_i \xi_i \sigma_{\mathrm{SI}}^i/m_i$
    as a function of $m_V$ for $m_{h'}=300$~GeV and $m_\chi=500$~GeV.
    The top-left, top-right, bottom-left, and bottom-right panels
    correspond to $s_\theta=0.2$, $0.1$, $0.01$, and $0.003$, respectively.
    In each panel, $v_s$ is chosen to reproduce the observed DM relic
    abundance at each point.
    The thick gray curves show the total contribution,
    while the black and blue dashed curves show the individual
    contributions from $\chi$
    ($\xi_{\chi+\bar{\chi}}\sigma_{\mathrm{SI}}^\chi/m_\chi$)
    and $V$ ($\xi_V\sigma_{\mathrm{SI}}^V/m_V$), respectively.
    The purple shaded regions are excluded by LZ~\cite{LZ:2024zvo},
    while the purple dashed lines indicate the projected sensitivity
    of XLZD for an exposure of
    $200~\mathrm{t\cdot yr}$~\cite{XLZD:2024nsu}.
    The gray hatched regions indicate the neutrino fog~\cite{Billard:2021uyg}.}
    \label{Fig:effective_cross_section_mhp300}
\end{figure}
Figure~\ref{Fig:effective_cross_section_mhp300} shows the numerical results for $m_{h'} < m_\chi$. We take $m_{h'}=300$~GeV and $m_\chi=500$~GeV, as in Fig.~\ref{Fig:Omega_012_parameter_mhp300}. The top-left, top-right, bottom-left, and bottom-right panels correspond to $s_\theta=0.2$, $0.1$, $0.01$, and $0.003$, respectively. In each panel, $v_s$ is chosen to obtain the measured DM relic density. 
We find $s_\theta \gtrsim 0.2$ is already excluded by the LZ experiment. 
For $s_\theta=0.1$, the region with $m_\chi \lesssim m_V \lesssim 2m_\chi-m_{h'}$, in which the efficient bouncing effect leads to $\xi_V\simeq0.1\%$, evades the LZ constraint and can be probed by XLZD. The other mass range for $m_V$ is already excluded. Thus, this parameter region is testable by XLZD.
For $s_\theta=0.01$, the region with $m_{h'}\lesssim m_V \lesssim m_\chi$, in which $V$ behaves as secluded DM, evades the LZ constraint and can be probed by XLZD. 
We find that the region, with $m_V \lesssim m_{h'}$ is excluded by the LZ experiment. 
In this region the main component of the DM energy density is determined by the number density of $V$, 
and a pair of $V$ can annihilate only into the SM particles. Thus, the model is similar to a single-component Higgs portal DM model, as discussed in Sec.~\ref{sec:Y-for-mV<mchi}, and is severely constrained by the direct detection experiments. 
For $s_\theta\lesssim0.003$, 
very narrow region, $m_V \simeq m_{h'}$, is consistent with the current upper bound and is testable by XLZD. 
The region with $m_V \gtrsim m_{h'}$ is also consistent with the LZ result but lies within the neutrino fog. 
Thus, we need to rely on other experiments to test this parameter region. 
These results imply that the region with $m_V<m_{h'}<m_\chi$ is excluded by LZ because $V$ is not secluded DM and constitutes almost all of the DM ($\xi_V\simeq1$).

\begin{figure}[tbp]
    \centering
    \includegraphics[width=0.48\linewidth]{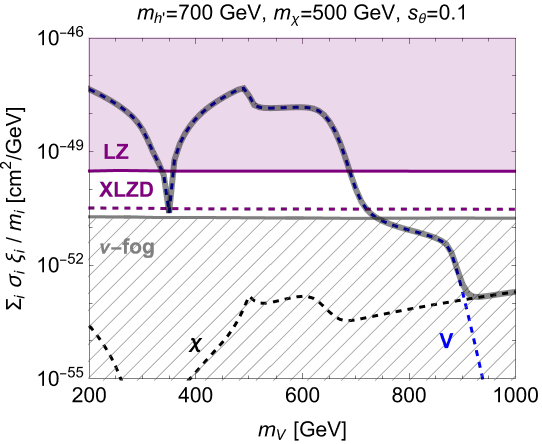}
    \includegraphics[width=0.48\linewidth]{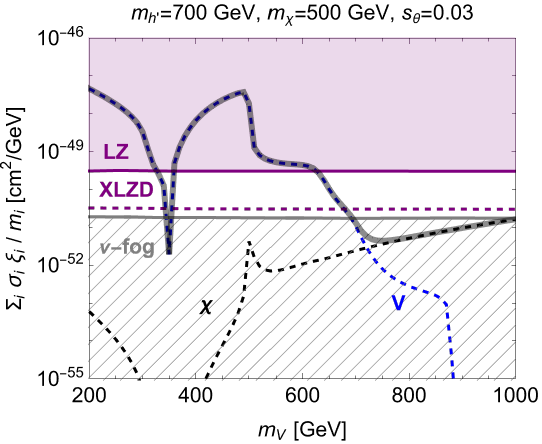}
    \caption{Similar to figure~\ref{Fig:effective_cross_section_mhp300} but with $m_{h'}=700$~GeV. The left and panels
    correspond to $s_\theta=0.1$, and $0.03$, respectively.}
    \label{Fig:effective_cross_section_mhp700}
\end{figure}

We next discuss the case for $m_{h'} > m_\chi$. 
Two representative results for $s_\theta = 0.1$ and $0.03$ are shown in Fig.~\ref{Fig:effective_cross_section_mhp700}. 
For $m_V \lesssim m_\chi$, 
$V$ is the dominant DM component, and a pair of $V$ particles annihilates mainly into the SM particles. Thus, the model is almost the Higgs portal DM and is excluded by the LZ experiment, except for the $h'$ resonant region, $m_V \simeq m_{h'}/2$.
For $m_\chi \lesssim m_V \lesssim m_{h'}$, we find that the model is excluded by the LZ experiment if $s_\theta \gtrsim 0.03$. 
For $m_{h'} \lesssim m_V$, the number density of $V$ drastically decreases due to $VV \to h'h'$ as shown in Fig.~\ref{Fig:Omega_012_parameter_mhp700}. Consequently, the contribution of $V$, $\xi_V \sigma_\text{SI}^V / m_V$, is small,
and the combined signal tends to lie in the neutrino fog as shown in Fig.~\ref{Fig:effective_cross_section_mhp700}. 
In this region, however, $\xi_{\chi + \bar{\chi}} \sigma_\mathrm{SI}^\chi/m_\chi$ can be large if large $\alpha_D$ is required to obtain the correct relic abundance. In that case, $\sum_i \xi_i \sigma_\mathrm{SI}^i/m_i$ can be large enough to be detected in the direct detection experiments.

\begin{figure}[tbp]
    \centering
    \includegraphics[width=0.47\linewidth]{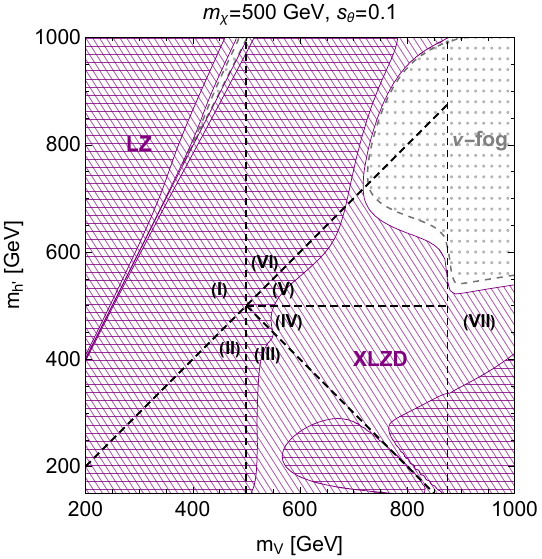}
    \includegraphics[width=0.47\linewidth]{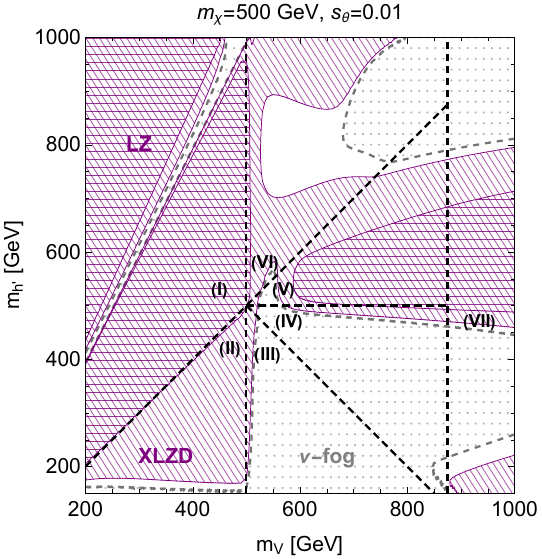}
    \caption{
    The direct detection constraints and prospects in the $(m_V,m_{h'})$ plane for $m_\chi=500$~GeV, with $s_\theta=0.1$ (left) and $0.01$ (right). At each point, $v_s$ is chosen to obtain the right amount of the DM relic abundance. The purple cross-hatched regions are excluded by LZ~\cite{LZ:2024zvo}, while the regions with single purple hatching indicate the projected reach of XLZD~\cite{XLZD:2024nsu}. The gray dotted regions bounded by gray dashed curves indicate the neutrino fog~\cite{Billard:2021uyg}. The black dashed lines divide the plane into seven regions, as defined in the text.
    }
    \label{Fig:DD_summary}
\end{figure}

We extend our analysis by varying $m_{h'}$ as well as $m_V$. 
We use the same parameters as in Fig.~\ref{Fig:PU_summary}, 
and the results are shown in Fig.~\ref{Fig:DD_summary}. 
For convenience, we divide the parameter space into the following regions:
\begin{align*}
    &\text{Region (I):} && m_V < \min(m_{h'},m_\chi),\\
    &\text{Region (II):} && m_{h'} < m_V < m_\chi,\\
    &\text{Region (III):} && m_\chi < m_V < 2 m_\chi - m_{h'}, \\
    &\text{Region (IV):} && 2 m_\chi - m_{h'} < m_V < 2m_\chi - m_h \text{ and } m_{h'} < m_\chi, \\
    &\text{Region (V):} && m_{h'} < m_V < 2m_\chi - m_h \text{ and }  m_{h'} > m_\chi, \\
    &\text{Region (VI):} && m_{\chi} < m_V  < \min(m_{h'}, 2m_\chi - m_h), \\
    &\text{Region (VII):} && m_V  > 2m_\chi - m_h. 
\end{align*}

In Region (I), most of the region except for $m_V\simeq m_{h'}/2$ is excluded by LZ, since $V$ constitutes almost all of the DM, as discussed in Sec.~\ref{Sec:relic_constraint}.

In Region (II), although $V$ is lighter than $\chi$, it behaves as secluded DM. 
Its relic abundance is determined by $VV \to h'h'$, whereas $\sigma_\text{SI}^V$ is proportional to $s_\theta^2$. Thus, the constraint from the LZ experiment can be evaded for the smaller value of $s_\theta$. Note that $\xi_V$ and $\xi_{\chi+\bar{\chi}}$ are comparable in this region, as shown in Fig.~\ref{Fig:Omega_012_parameter_mhp300}.

In Region (III), the number density of $V$ is small, but the bouncing effect, via $\chi \bar{\chi} \to Vh'$, makes the model testable by enhancing $\xi_V$. Consequently, the model is testable by XLZD for $s_\theta = 0.1$. For smaller $s_\theta$, such as $s_\theta = 0.01$, due to the small $s_\theta$ suppression in $\sigma_\text{SI}^V$, the parameter points lies in the neutrino fog. 

In Region (IV), 
$V$ can be created by the bouncing effect not through $\chi \bar{\chi} \to Vh'$ but $\chi \bar{\chi} \to Vh$. Thus, the bouncing effect is suppressed by $s_\theta^2$, 
and we can regard the model as the single-component pNG DM. Note that the SI cross section of $\chi$ is proportional to $\alpha_D^4 s_\theta^2$. Since $\alpha_D$ is large and independent of $s_\theta$ in this region as shown in Fig.~\ref{Fig:PU_summary}, the model can be probed by XLZD for large $s_\theta$, such as $s_\theta = 0.1$.

In Region (V), $VV \to h'h'$ efficiently reduces the number of $V$, and the pNG DM is the main DM component. Since the $\chi \bar{\chi}$ annihilation cross section is proportional to $(v^2/v_s^2) s_\theta^2$, the smaller values of $v_s$ are required for the smaller $s_\theta$ to obtain the correct relic density. As a result, large values of $\alpha_D$ are required, as can be seen from Fig.~\ref{Fig:PU_summary}. Thus, direct detection experiments is still relevant to probe this parameter region. 

In Region~(VI), the dominant annihilation channel of $V$ is $VV \to \chi\bar{\chi}$, which is not suppressed by $s_\theta$, whereas the $\chi\bar{\chi}$ annihilation cross section is suppressed by $s_\theta^2$.
Thus, $V$ annihilates efficiently, and the pNG is the dominant component.  
 Also, $\xi_{\chi+\bar{\chi}}/\xi_V$ increases as $s_\theta$ decreases. 
 This is because the small values of $s_\theta$ requires large values of $v/v_s$ to obtain the correct relic abundance of $\chi$, leading to large value of $\alpha_D$, and resulting in large value of $V$ annihilation cross section. 
For $s_\theta=0.1$, the two annihilation cross sections can be comparable, resulting in a sizable $\xi_V$ as shown in Fig~\ref{Fig:Omega_012_parameter_mhp700}. Consequently, much of this region is excluded by LZ.
For $s_\theta=0.01$, the $\chi\bar{\chi}$ annihilation cross section becomes much smaller, and pNG DM constitutes almost all of the DM. However, large $\alpha_D$ enhances $\sigma_\mathrm{SI}^\chi$ as in Region~(V) and makes part of this region testable by XLZD.
Note that, the $\chi \bar{\chi}$ annihilation cross section is resonantly enhanced by exchanging $h'$ in the $s$-channel in the vicinity of $m_{h'} = 2 m_\chi$. In that region, the model is essentially the same as the single component secluded $V$ DM model and can be probed by XLZD for $s_\theta = 0.01$, as in Region~(II).

In the region (VII), 
the $V$ contribution to the DM energy density is tiny and the model is essentially the same as the single component pNG DM model.

Consequently, the model can be probed by future direct detection
experiments through three distinct mechanisms, namely,
the bouncing effect, $V$ behaving as secluded DM, and the enhancement of $\sigma_\text{SI}^\chi$ due to a large $\alpha_D$.

\section{Heavy scalar search}\label{sec:HeavyScalarSearch}

In this section, we discuss collider searches for the heavy scalar $h'$. We focus on the $pp\to h'\to ZZ$ and $pp\to h'\to hh$ channels.Using the narrow width approximation (NWA), we factorize the cross section into the $h'$ production cross section $\sigma_{pp\to h'}$ and the branching ratio for the corresponding decay,
\begin{align}
  \sigma_{pp\to h'\to ZZ} =& \sigma_{pp\to h'} \times \mathrm{BR}(h'\to ZZ),\\
  \sigma_{pp\to h'\to hh} =& \sigma_{pp\to h'} \times \mathrm{BR}(h'\to hh).
\end{align}
The $h'$ couplings to SM particles are given by $s_\theta$ times the corresponding couplings of the SM Higgs boson, such as $g_{h'ZZ} = s_\theta g_{hZZ}^\text{SM}$. 
The production cross section is therefore given by
\begin{align}
    \sigma_{pp\to h'} &= s_\theta^2 \times \sigma^{\mathrm{SM}}_{pp \to h}(m_h = m_{h'}),
\end{align}
where $\sigma^{\mathrm{SM}}_{pp \to h}(m_h = m_{h'})$ is the $h$ production cross section predicted in the SM, with replaced $m_h$ by $m_{h'}$.
The decay width of $h'$ into SM particles is also given by $\Gamma_{h' \to \mathrm{SM}} = s_\theta^2 \Gamma^\mathrm{SM}_{h}(m_h = m_{h'})$, where $\Gamma^\mathrm{SM}_{h}(m_h = m_{h'})$ is total decay width of the Higgs in the SM, with replaced $m_{h}$ by $m_{h'}$, and thus the relevant branching ratio is given by
\begin{align}
    \mathrm{BR}(h' \to ZZ)
    =&
    \frac{\Gamma_{h' \to ZZ}}
    { s_\theta^2 \Gamma^\mathrm{SM}_{h}(m_h = m_{h'})  
        + \Gamma_{h' \to \chi \bar{\chi}} 
        + \Gamma_{h' \to VV}
        + \Gamma_{h' \to hh}
    }
,\\
    \mathrm{BR}(h' \to hh)
    =&
    \frac{\Gamma_{h' \to hh}}
    {
        s_\theta^2 \Gamma^\mathrm{SM}_{h}(m_h = m_{h'})  
        + \Gamma_{h' \to \chi \bar{\chi}} 
        + \Gamma_{h' \to VV}
        + \Gamma_{h' \to hh}
    }
,
\end{align} 
where 
\begin{align}
    \Gamma_{h' \to ZZ}
    &=
    s_\theta^2 
    \times
    \Gamma^\mathrm{SM}_{h \to ZZ}(m_h = m_{h'})
    \theta(m_{h'} -2 m_Z),
    \\
    \Gamma_{h' \to \chi \bar{\chi}}
    &=
    \frac{1}{16 \pi}
    \frac{g_{\chi \chi h'}^2}{m_{h'}}
    \sqrt{1-\frac{4m_\chi^2}{m_{h'}^2}}
    \theta(m_{h'} -2 m_\chi),
    \\
    \Gamma_{h' \to VV}
    &=
    \frac{1}{32 \pi}
    \frac{g_{VV h'}^2}{m_{h'}}
    \left(2+\frac{(m_{h'}^2-2m_V^2)^2}{4m_V^4}\right)
    \sqrt{1-\frac{4m_V^2}{m_{h'}^2}}
    \theta(m_{h'} -2 m_V),
    \\
    \Gamma_{h' \to hh}
    &=
    \frac{1}{32 \pi}
    \frac{g_{hhh'}^2}{m_{h'}}
    \sqrt{1-\frac{4m_h^2}{m_{h'}^2}}
    \theta(m_{h'} -2 m_h).
\end{align}
Here, $\theta$ is the Heaviside function.
\begin{figure}[tbp]
    \centering
    \includegraphics[width=0.48\linewidth]{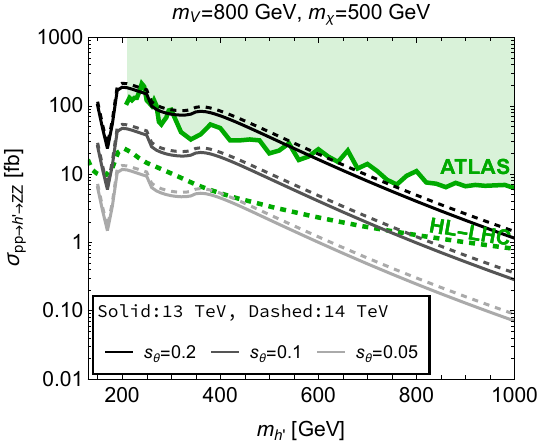}
    \includegraphics[width=0.48\linewidth]{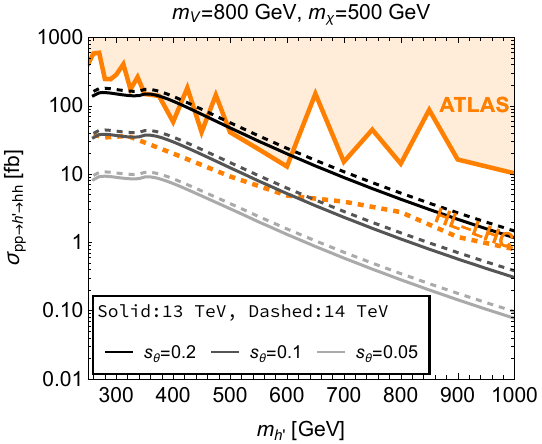}
    \caption{
    The $\sigma_{pp \to h' \to ZZ/hh}$ as a function of $m_{h'}$. The black, darker gray, and lighter gray curves indicate $s_\theta = 0.2,0.1$, and $0.05$, respectively. The solid (dashed) curve is for $\sqrt{s} =13$ TeV ($\sqrt{s} =14$). The green and orange regions are excluded by ATLAS experiment~\cite{ATLAS:2020tlo,ATLAS:2021ifb}. The region above the green and orange dashed curves can be  probed by the HL-LHC~\cite{ATLAS:2025eii}. We take $m_V = 800$ GeV and $m_\chi = 500$ GeV, and $v_s$ is chosen to obtain the right amount of the DM relic abundance.
    }
    \label{Fig:hp_search}
\end{figure}
We evaluate $\sigma_{pp\to h'\to ZZ}$ and $\sigma_{pp\to h'\to hh}$ and compare them with 
the upper limits from ATLAS~\cite{ATLAS:2020tlo,ATLAS:2021ifb}
and the expected HL-LHC limits at $3~\mathrm{ab}^{-1}$~\cite{ATLAS:2025eii}.
We evaluate 
$\sigma^{\mathrm{SM}}_{pp \to h}(m_h = m_{h'})$,
$\Gamma^\mathrm{SM}_{h}(m_h = m_{h'})$,
and $\Gamma^\mathrm{SM}_{h \to ZZ}(m_h = m_{h'})$
using the result by the LHC Higgs Cross Section Working Group~\cite{LHCHiggsCrossSectionWorkingGroup:2016ypw}.

Figure~\ref{Fig:hp_search} shows $\sigma_{pp\to h' \to ZZ}$ and $\sigma_{pp\to h' \to hh}$ as functions of $m_{h'}$, together with the observed ATLAS limits and the projected HL-LHC sensitivities. We fix $m_V=800$~GeV, $m_\chi=500$~GeV, and $v_s$ is chosen to obtain the measured DM relic density. 
We find that the $ZZ$ channel gives a stronger bound than the $hh$ channel. 
Since both production cross sections are proportional to $s_\theta^2$, the constraints become weaker for the smaller values of $s_\theta$. 
Dips in $\sigma_{pp\to h'\to ZZ}$ at $m_{h'}\simeq2m_W$ 
are due to the opening of the $h'\to W^+W^-$ channel, which reduces $\mathrm{BR}(h'\to ZZ^{*})$ until the $h'\to ZZ$ channel becomes kinematically open.
The ATLAS searches exclude most of the region with $m_{h'} \lesssim 600$ GeV for $s_\theta = 0.2$. 
However, there are no current constraints for $s_\theta \lesssim 0.1$. 
The HL-LHC can probe the smaller $s_\theta$ regime. 
It can probe $m_{h'} \lesssim 1$~TeV in both the $ZZ$ and $hh$ channels for $s_\theta =0.2$, 
and $m_{h'} \lesssim 750$~GeV for $s_\theta = 0.1$.  
In the $ZZ$ channel, the HL-LHC is expected to probe smaller values of $s_\theta$, down to $s_\theta\simeq0.05$, near the top-quark pair production threshold, $m_{h'}\simeq2m_t$. 
We find that the direct searches for $h'$ can probe smaller values of $s_\theta$
compared to the Higgs coupling measurements, which can probe $s_\theta>0.148$ at the HL-LHC as discussed in Sec.~\ref{sec:Higgs_couplings}.

\begin{figure}[tbp]
    \centering
    \includegraphics[width=0.47\linewidth]{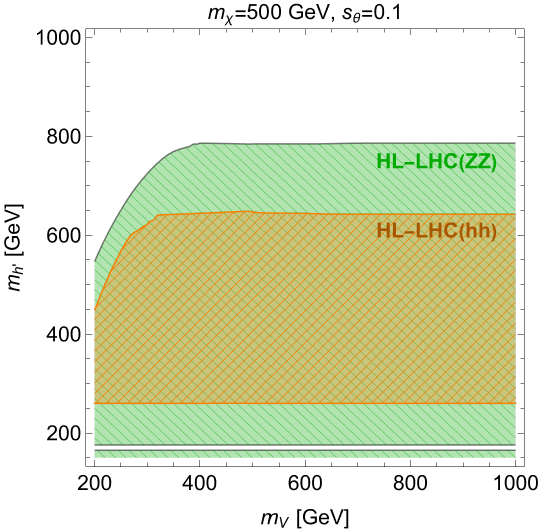}
    \caption{
    Projected HL-LHC reach in the $(m_V,m_{h'})$ plane for $m_\chi=500$~GeV and $s_\theta=0.1$. At each point in this plane, $v_s$ is chosen to obtain the right amount of the DM relic abundance. The green and orange hatched regions can be probed by the $pp\to h'\to ZZ$ and $pp\to h'\to hh$ searches~\cite{ATLAS:2025eii}, respectively.
    }
    \label{Fig:HP_summary}
\end{figure}

Figure~\ref{Fig:HP_summary} shows the projected HL-LHC reach in the $(m_V,m_{h'})$ plane with the same parameters as in the left panel of Figs.~\ref{Fig:PU_summary} and \ref{Fig:DD_summary}.
For $m_{h'}<2m_V$, the projected reach is almost independent of $m_V$.
In that region, the $ZZ$ and $hh$ searches for $s_\theta = 0.1$ can probe $m_{h'}$ up to about $800~\mathrm{GeV}$ and $650~\mathrm{GeV}$, respectively.
However, the sensitivity is weakened for $m_{h'} > 2 m_V$
because the decay channel $h'\to VV$ opens and the branching ratios of $h'\to ZZ$ and $h'\to hh$ decrease.
We also find a narrow region around $m_{h'}\simeq2m_W$ that cannot be probed by the $ZZ$ search due to the dip in $\sigma_{pp\to h'\to ZZ}$ discussed above.

\section{Conclusion}\label{sec:conclusion}
In this work, we have revisited the pNG DM model proposed in Ref.~\cite{Abe:2022mlc}, focusing on the two-component DM scenario in which the pNG DM $\chi$ and the vector DM $V$ coexist. We have investigated whether the coexistence of these two DM components makes the model testable in future experiments while satisfying the current experimental and theoretical constraints.

We found that the bouncing effect keeps $\xi_V \simeq \mathcal{O}(10^{-3})$ for $m_\chi < m_V < 2 m_\chi - m_{h'}$.
For $m_{h'} < m_V < m_\chi$, 
the abundances of $\chi$ and $V$ are independently determined, and their annihilation cross sections for $\chi \bar{\chi}$ and $VV$ are comparable. As a result, we find $\xi_V \sim \xi_{\chi+\bar{\chi}}$ in that mass regime. 
Thus, this model realizes the two-component scenario in a wide parameter space.

\begin{figure}[tbp]
    \centering
    \includegraphics[width=.49\linewidth]{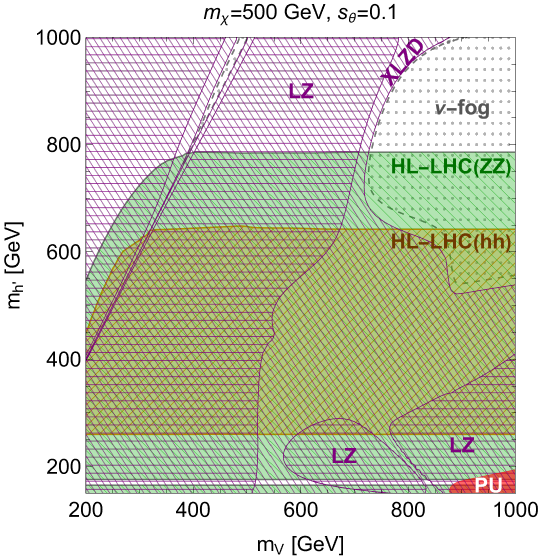}
    \includegraphics[width=.49\linewidth]{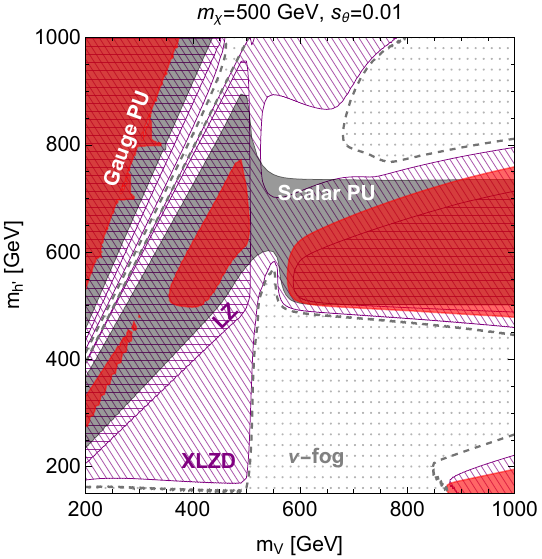}
    \caption{
    Summary plot for the current constraints and future prospects of the direct detection experiments (Fig.~\ref{Fig:DD_summary}) and the projected HL-LHC reach (Fig.~\ref{Fig:HP_summary}) with with the PU bounds (Fig.~\ref{Fig:PU_summary}). 
    }
    \label{Fig:summary}
\end{figure}

After finding the parameter space in which the two-component scenario is realized, 
we investigated the current bounds and future prospects for DM direct detection and the $h'$ search at the LHC. 
Together with the PU bound, we summarize our findings in Fig.~\ref{Fig:summary}.
For the larger value of $s_\theta$, the PU bound has little impact, and both the XLZD and HL-LHC can cover wide regions of the parameter space. 
The $h'$ searches at the HL-LHC can probe most of the region with $m_{h'}\lesssim800$~GeV. In particular, the HL-LHC reach extends beyond that of XLZD both near the $h'$ resonance at $m_V\simeq m_{h'}/2$ and in parts of the parameter space where the direct detection signal lies within the neutrino fog.
For the smaller value of $s_\theta$, the HL-LHC searches for $h'$ have no sensitivity to the model, and the PU bound strongly constrains the parameter space. However, the DM direct detection experiments can still probe some regions of the parameter space. 
As shown in Fig.~\ref{Fig:PU_summary}, even in the parameter space that satisfies the PU bounds, a large gauge coupling ($\alpha_D>1$) is required to reproduce the correct relic abundance. 
However, the gauge coupling remains well within the perturbative regime ($\alpha_D<0.1$) in most of the region with $m_{h'}\lesssim m_V\lesssim m_\chi$, corresponding to the bottom-left corner of the right panel.  
In this region, the two-component scenario is realized, and the model is probed by XLZD.

Our results demonstrate that the coexistence of vector DM and pNG DM makes the model testable in future direct detection experiments. Furthermore, heavy scalar searches at the HL-LHC provide a complementary probe of the model, even in regions where direct detection is challenging due to the neutrino fog.

\section*{Acknowledgments}
\noindent
T.I. gratefully acknowledges the Public Trust Iwai Hisao Memorial Tokyo Scholarship Fund for the financial support.
We draw Feynman diagrams using \texttt{Tikz-feynHand}~\cite{Ellis:2016jkw,Dohse:2018vqo}.

\appendix
\section{DM annihilation cross sections}
\label{app:annihilation}
We give the leading non-relativistic tree-level expressions for $\sigma v$,
the cross section times the relative velocity before thermal averaging.
Away from resonances and kinematic thresholds, the thermally averaged cross section
$\langle \sigma v \rangle$ can be well approximated by $\sigma v$ in the non-relativistic limit.
The full expressions for the two-scalar channels are very lengthy, containing terms up to $s_\theta^4$ at amplitude level. 
We therefore retain only the leading explicit power of $s_\theta$,
while keeping the full $c_\theta$ dependence unexpanded.
For all other channels, we retain the full $\theta_h$ dependence.

\subsection{pNG DM}
We define the two-body phase-space factor for a final state
$i j$ with invariant mass squared $s$ as
\begin{equation}
  \beta_{ij}(s)
  \equiv
  \frac{\lambda^{1/2}(s,m_i^2,m_j^2)}{s}
  =
  \sqrt{
  1-\frac{2(m_i^2+m_j^2)}{s}
  +\frac{(m_i^2-m_j^2)^2}{s^2}},
\end{equation}
where
\begin{equation}
  \lambda(x,y,z)
  =x^2+y^2+z^2-2xy-2xz-2yz.
\end{equation}
For the nonrelativistic annihilation processes considered below,
we define $r_i$ by
\begin{align}
r_i=m_i/m_\chi, 
\end{align}
and evaluate the leading coefficients at
$s=4m_\chi^2$. Unless otherwise stated, the phase-space factor
without an explicit argument denotes
\begin{equation}
  \beta_{ij}
  \equiv \beta_{ij}(4m_\chi^2)
  =
  \frac14
  \sqrt{\left[4-(r_i+r_j)^2\right]
        \left[4-(r_i-r_j)^2\right]}.
\end{equation}
The conversion cross section is given by 
\begin{equation}
     (\sigma v)_{\chi\bar\chi\to VV}
     =\frac{m_\chi^2}{16\pi v_s^4}\beta_{VV}
     \left\{2r_V^4F_V^2+
     \left[(2-r_V^2)F_V-\frac{4\beta_{VV}^2}{2-r_V^2}\right]^2\right\},
\end{equation}
where
\begin{equation}
     F_V=1+s_\theta^2\frac{r_h^2}{4-r_h^2}
           +c_\theta^2\frac{r_{h'}^2}{4-r_{h'}^2}.
\end{equation}
The semi-annihilation cross section starts at $p$-wave and is given by 
\begin{equation}
     (\sigma v)_{\chi\bar\chi\to Vh'}
     =\frac{m_\chi^2}{96\pi v_s^4}
     \frac{p_\chi^2}{m_\chi^2}c_\theta^2\beta_{Vh'}
     \left(2r_V^2 A_{Vh'}^2+B_{Vh'}^2\right)
     +\mathcal{O}(p_\chi^4),
\end{equation}
where
\begin{align}
     A_{Vh'}&=
     \frac{4r_V^2}{4-r_V^2}
     -\frac{8r_{h'}^2}{4-r_V^2-r_{h'}^2},\\
     B_{Vh'}&=
     \frac{4+r_V^2-r_{h'}^2}{4}A_{Vh'}
     +\frac{32r_{h'}^2\beta_{Vh'}^2}{(4-r_V^2-r_{h'}^2)^2}.
\end{align}
Here, $p_\chi \equiv |\boldsymbol{p}_\chi|
= |\boldsymbol{p}_{\bar\chi}|$ is the magnitude of the
three-momentum of either incoming particle in the center-of-mass
frame, where $\boldsymbol{p}_{\bar\chi}=-\boldsymbol{p}_\chi$.
Typically,
$p_\chi^2/m_\chi^2 \simeq 3/40$ at freeze-out timing $m_\chi/T\simeq 20$.
The result for $\chi\bar\chi\to Vh$ follows by replacing
$m_{h'}\to m_h$ and $c_\theta^2\to s_\theta^2$.

The two-scalar cross sections are
\begin{align}
     (\sigma v)_{\chi\bar\chi\to h'h'}
     &=\frac{m_\chi^2}{64 \pi v_s^4}\beta_{h'h'}
     \left[\frac{8 r_{h'}^2(r_{h'}^2-1)}
     {(2-r_{h'}^2)(4-r_{h'}^2)}\right]^2
     +\mathcal O(s_\theta^2),
     \\
     (\sigma v)_{\chi\bar\chi\to hh'}
     &=\frac{m_\chi^2}{32\pi v_s^4}s_\theta^2 r_{h'}^4\beta_{hh'}
     \left[\frac{4+r_h^2+r_{h'}^2}{4-r_{h'}^2}
     -\frac{4r_h^2}{4-r_h^2-r_{h'}^2}\right]^2
     +\mathcal O(s_\theta^3),
     \\
     (\sigma v)_{\chi\bar\chi\to hh}
     &=\frac{m_\chi^2}{64 \pi v^2v_s^2}s_\theta^2\beta_{hh}
     \left[\frac{8 (r_{h'}^2-r_h^2)(2+r_h^2)}
     {(4-r_h^2)(4-r_{h'}^2)}\right]^2
     +\mathcal O(s_\theta^3).
\end{align}
For SM fermions and massive gauge bosons,
\begin{align}
     (\sigma v)_{\chi\bar\chi\to f\bar f}
     &=\frac{N_c^f m_f^2}{4\pi v^2v_s^2}
     s_\theta^2c_\theta^2\beta_{f\bar f}^3
     \left[\frac{4(r_{h'}^2-r_h^2)}
     {(4-r_h^2)(4-r_{h'}^2)}\right]^2,\\
     (\sigma v)_{\chi\bar\chi\to XX}
     &=\frac{\delta_X m_\chi^2}{4\pi v^2v_s^2}
     s_\theta^2c_\theta^2\beta_{XX}
     \left(1-r_X^2+\frac34r_X^4\right)
     \left[\frac{4(r_{h'}^2-r_h^2)}
     {(4-r_h^2)(4-r_{h'}^2)}\right]^2.
\end{align}
Here $N_c^f=3$ (1) for quarks (leptons), and $XX=W^+W^-,ZZ$,
with $\delta_W=2$ and $\delta_Z=1$.

\subsection{Vector DM}
We define $\rho_i$ and $\beta_{ij}^V$ as
\begin{align}
\rho_i=&m_i/m_V,\\
\beta_{ij}^V =& \left.\beta_{ij}\right|_{m_\chi \to m_V, r_i \to \rho_i, r_j \to \rho_j}.
\end{align}

The conversion cross section is given by by
\begin{equation}
     (\sigma v)_{VV\to\chi\bar\chi}
     =\frac{m_V^2}{72\pi v_s^4}\beta_{\chi\bar\chi}^V
     \left[2A_{\chi\bar\chi}^2+
     \left(A_{\chi\bar\chi}-4(\beta_{\chi\bar\chi}^V)^2\right)^2\right],
\end{equation}
where
\begin{equation}
     A_{\chi\bar\chi}=1+s_\theta^2\frac{\rho_h^2}{4-\rho_h^2}
     +c_\theta^2\frac{\rho_{h'}^2}{4-\rho_{h'}^2}.
\end{equation}
For $V\chi\to h'\chi$, evaluated at $s=(m_V+m_\chi)^2$, we obtain
\begin{equation}
     (\sigma v)_{V\chi\to h'\chi}
     =\frac{m_V^2}{12\pi v_s^4}c_\theta^2
     \frac{1+\rho_\chi}{\rho_\chi}\gamma_{h'\chi}^3
     \left[\frac{1}{1+2\rho_\chi-\rho_\chi\rho_{h'}^2}
     +\frac{\rho_{h'}^2}{2\rho_\chi^2+\rho_\chi-\rho_{h'}^2}\right]^2,
\end{equation}
where
\begin{equation}
     \gamma_{h'\chi}=
     \frac{\sqrt{(1-\rho_{h'}^2)[(1+2\rho_\chi)^2-\rho_{h'}^2]}}
     {2(1+\rho_\chi)}.
\end{equation}
The $h\chi$ final state follows
by replacing $m_{h'}\to m_h$ and $c_\theta^2\to s_\theta^2$.

The two-scalar cross sections are
\begin{align}
    (\sigma v)_{VV\to h'h'}
    &=
    \frac{m_V^2 c_\theta^4}{144\pi v_s^4}\,
    \beta_{h'h'}^V
    \left(
    2A_{h'h'}^2+B_{h'h'}^2
    \right),
    \\
    (\sigma v)_{VV\to hh'}
    &=
    \frac{m_V^2 c_\theta^2}{72\pi v_s^4}\,
    \beta_{hh'}^V
    \left(
    2A_{hh'}^2+B_{hh'}^2
    \right),
    \\
    (\sigma v)_{VV\to hh}
    &=
    \frac{m_V^2 c_\theta^6}{144\pi v^2 v_s^2}\,
    \beta_{hh}^V
    \left(
    2A_{hh}^2+B_{hh}^2
    \right),
\end{align}
where
\begin{align}
    A_{h'h'}
    &=
    \frac{2+\rho_{h'}^2}{2-\rho_{h'}^2}
    -\frac{3 \rho_{h'}^2}{4-\rho_{h'}^2}
    +\mathcal O(s_\theta^2),
    \\
    B_{h'h'}
    &=
    \frac{6(2-\rho_{h'}^2)}{4 - \rho_{h'}^2}
    +\mathcal O(s_\theta^2),
    \\
    A_{hh'}
    &=
    s_\theta
    \left(
    1-\frac{8}{4-\rho_h^2-\rho_{h'}^2}
    +\frac{\rho_h^2+2\rho_{h'}^2}
    {4-\rho_{h'}^2}
    \right)
    +\mathcal O(s_\theta^2),
    \\
    B_{hh'} 
    &=
    s_\theta
    \left(
    1
    -\frac{8(1 + {\beta_{hh'}^{V2}})}{4-\rho_h^2-\rho_{h'}^2}
    +\frac{\rho_h^2+2\rho_{h'}^2}
    {4-\rho_{h'}^2}
    \right)
    +\mathcal O(s_\theta^2),
    \\
    A_{hh} 
    &=  
    B_{hh}
    =
    2s_\theta
    \frac{
    (\rho_{h}^2-\rho_{h'}^2)(2+\rho_h^2)
    }{
    (4-\rho_h^2)(4-\rho_{h'}^2)
    }
    +\mathcal O(s_\theta^2).
\end{align}
For SM final states,
\begin{align}
     (\sigma v)_{VV\to f\bar f}
     &=\frac{N_c^f m_f^2}{3\pi v^2v_s^2}
     s_\theta^2c_\theta^2(\beta_{f\bar f}^{V})^3
     \left[\frac{\rho_{h'}^2-\rho_h^2}
     {(4-\rho_h^2)(4-\rho_{h'}^2)}\right]^2,\\
     (\sigma v)_{VV\to XX}
     &=\frac{\delta_X m_V^2}{48\pi v^2v_s^2}
     s_\theta^2c_\theta^2\beta_{XX}^V
     \left(1-\rho_X^2+\frac34\rho_X^4\right)
     \left[\frac{4(\rho_{h'}^2-\rho_h^2)}
     {(4-\rho_h^2)(4-\rho_{h'}^2)}\right]^2.
\end{align}

\bibliography{refs,ref_DM-exp}

\end{document}